\documentclass[twocolumn,trackchanges]{aastex701}
\DeclareUnicodeCharacter{02BB}{\textquoteleft} 

\usepackage{amsmath} 
\usepackage{tabularx,booktabs} 
\usepackage{gensymb} 
\usepackage{subcaption} 
\usepackage[utf8]{inputenc}
\usepackage{xcolor}
\usepackage{float}  
\usepackage{braket}

\begin{document}

\title{The Galactic Fossil Record of Neutron Star Mergers: Mapping $r$-process Enrichment from Stars to Planetary Systems}

\author[orcid=0009-0001-5247-2291,sname='Ruiz-Rocha']{Krystal Ruiz-Rocha}
\affiliation{Department of Physics, Fisk University, Nashville, TN 37208, USA}
\affiliation{Department of Physics and Astronomy, Vanderbilt University, Nashville, TN 37235, USA}
\affiliation{Department of Astronomy and Astrophysics, University of California, Santa Cruz, CA 95064, USA}
\email{kruizrocha@fisk.edu}

\author[orcid=0000-0001-8523-1171,sname='Shen']{Sijing Shen}
\affiliation{Institute of Theoretical Astrophysics, University of Oslo, PO Box 1029 Blindern, 0315 Oslo, Norway}
\email{sijing.shen@astro.uio.no}

\author[orcid=0000-0001-7493-7419,sname='Soares-Furtado']{Melinda Soares-Furtado}
\affiliation{Department of Astronomy, University of Wisconsin--Madison, 475 N. Charter Street, Madison, WI 53706, USA} 
\affiliation{Department of Physics, 2320 Chamberlin Hall, University of Wisconsin--Madison, 1150 University Avenue, Madison, WI 53706, USA}
\affiliation{Wisconsin Center for Origins Research, University of Wisconsin–Madison, 6515 Sterling Hall, 475 N. Charter St., Madison, WI 53706, USA}
\email{mmsoares@wisc.edu}

\author[orcid=0000-0002-3247-5081,sname='Ballard']{Sarah Ballard}
\affiliation{Department of Astronomy, University of Florida, Gainesville, FL 32611, USA}
\email{sarahballard@ufl.edu}

\author[orcid=0009-0005-5223-1606,sname='Carrasco']{Evan M. Carrasco}
\affiliation{Institute for Astronomy, University of Hawaiʻi at Mānoa, 2680 Woodlawn Drive, Honolulu, HI 96822, USA}
\email{evancarr@hawaii.edu}

\author[orcid=0000-0003-2558-3102,sname='Ramirez-Ruiz']{Enrico Ramirez-Ruiz} 
\affiliation{Department of Astronomy and Astrophysics, University of California, Santa Cruz, CA 95064, USA}
\email{enrico@ucolick.org}

\begin{abstract}
The present-day distribution of $r$-process elements in the Milky Way records not only their nucleosynthetic origin, but also their transport, mixing, and redistribution during Galactic assembly. We use the cosmological Milky Way simulation {\tt Eris}, enriched with neutron star merger ejecta, to trace this fossil record through the stellar and gaseous components of the Galaxy and into planet-forming environments. Although the bulge and disk contain $99.56\%$ of the selected stellar europium (Eu) inventory, highly $r$-process-enhanced (r-II) stars are preferentially associated with ex situ populations, preserving signatures of localized enrichment in smaller progenitor galaxies subsequently accreted by the Milky Way. Mixing and gas recycling progressively smooth the initially stochastic enrichment, while localized abundance variations persist in the disk. The delayed nature of neutron star mergers also produces substantial $r$-process enrichment beyond
the star-forming disk, extending into the outer Galactic gas and circumgalactic environment more prominently than enrichment from prompt supernovae. Only $32\%$ of the cumulative Eu production is accounted for in the selected stellar populations at $z=0$, consistent with a picture in which the extended spatial distribution of neutron star merger ejecta limits their incorporation into subsequent generations of stars. Near-solar-metallicity stars near the solar circle exhibit a dispersion of $0.15$ dex in [Eu/O], suggesting diversity in the radioactive inventories potentially inherited by rocky planets. The Galactic $r$-process fossil record thus connects neutron star mergers to hierarchical assembly, the enrichment of diffuse Galactic gas, and the chemical inheritance of planetary systems.
\end{abstract}


\section{Introduction}
\label{section:introduction}

The elemental abundance patterns of long-lived stars provide one of the most powerful tools for reconstructing the formation and chemical evolution of the Milky Way. Because stars preserve the composition of the interstellar medium from which they formed, they retain a fossil record of the nucleosynthetic events, chemical enrichment, and hierarchical assembly that shaped the Galaxy over billions of years \citep{Burbidge_1957,Pagel_2009,2008Sneden,2006CowanSneden,2019EPJA...55..203S,Chen2024,2024arXiv240608630M}. Different chemical elements trace distinct nucleosynthetic pathways and therefore probe complementary aspects of Galactic evolution.

Among these tracers, the heavy elements synthesized through rapid neutron capture (the $r$-process) are especially informative because they originate in comparatively rare astrophysical events. Their presence in low-metallicity stars demonstrates that robust $r$-process nucleosynthesis operated early in the history of the Milky Way \citep{Frebel2019,2022ApJ...936...84R}, while the large star-to-star variation in their abundances indicates that these enrichment events occurred far less frequently than core-collapse supernovae \citep{2004CowanThielmann,2018Macias}. The resulting abundance diversity implies that the early Milky Way was chemically unmixed with respect to $r$-process material \citep[e.g.,][]{2002Fields,2016ApJ...830...12M}. Individual enrichment events initially produced localized chemical inhomogeneities that were subsequently redistributed through turbulent mixing, gas accretion, galactic winds and fountains, ongoing star formation, and the hierarchical assembly of the Galaxy \citep{2001Travaglio,2015MNRAS.447..140V,Ramirez-Ruiz2015,Shen_2015,2017Shen,2018Naiman,2019MNRAS.483.5123H,2020MNRAS.494.4867V,2022ApJ...936L..26K,2023Kolborg,2022MNRAS.512.5258V,2025ApJ...994..193B,2026ApJ...997...33C,Kenoly2026}. The present-day distribution of $r$-process elements therefore constitutes a Galactic fossil record that encodes both the origin of the ejecta and the processes that transported and mixed them throughout cosmic time.

Identifying the dominant astrophysical site of the $r$-process has remained a longstanding challenge \citep[e.g.,][]{1994Takahashi,1994Woosley,1977Lattimer,1999Freiburghaus,2004CowanThielmann,2004Argast,2013Cescutti,2014Cescutti,2014Matteucci,2014Tsujimoto,2015MNRAS.447..140V,Macias2019,2021Cowan,Holmbeck2023,2026EPJA...62..105T}. A major breakthrough came with the discovery of GW170817, the first binary neutron star merger detected through gravitational waves by the Laser Interferometer Gravitational-Wave Observatory and Virgo \citep{2017aAbbott,2019Abbott}, together with its electromagnetic counterparts \citep{2017Sci...358.1556C,2017Abbot_EMcounterpart,2017Abbott_EMcounterpart2}. The inferred ejecta masses and the accompanying kilonova established neutron star mergers as prolific producers of heavy $r$-process nuclei \citep{Kasen2017}. Combined with empirical merger rates and Galactic abundance inventories, these observations suggest that neutron star mergers likely provide a major, and potentially dominant, contribution to heavy $r$-process enrichment in the nearby Universe \citep{Shen_2015,2018Hotokezaka,2018Naiman,2019ApJ...875..106C,2021MNRAS.505.5862W}.

Whether neutron star mergers alone can explain the earliest phases of Galactic enrichment remains an open question. Marked $r$-process enhancement has been observed in several ultra-faint dwarf galaxies \citep{2016Ji,Hansen_2017,2019Ji}, whose shallow gravitational potentials may be unable to retain binaries receiving substantial natal kicks \citep{2017Safarzadeh_Scannapieco}. Under standard binary evolution scenarios, neutron star binaries may travel significant distances before merging \citep{1999Bloom,2010Kelley}, potentially depositing their ejecta beyond the systems in which they formed. Binary evolution channels producing mergers within $\lesssim10$ Myr may alleviate this difficulty by allowing mergers to occur before the binaries escape their host galaxies \citep{2019Zevin,2019Safarzadeh,2019ApJ...872..105S}. 

Alternative production channels, including magnetorotational supernovae and compact-object accretion-disk outflows, have also been proposed because they more closely follow the star formation rate \citep{2012Winteler,2015Nishimura,2015Wehmeyer,2018Mosta,2018Halevi,1993Woosley,2017Vlasov,2019Siegel,2024ApJ...969..141Z,2024arXiv241002852I}. However, these models remain subject to significant theoretical uncertainties \citep{2024PhRvD.110h3024D} and presently lack the combination of observational support and Galactic chemical evolution constraints achieved by neutron star mergers \citep{Macias2019}. Throughout this work we therefore adopt neutron star mergers as the dominant source of heavy $r$-process enrichment and investigate the observable consequences of that hypothesis.

Interpreting the resulting abundance patterns requires accounting for the hierarchical assembly of the Milky Way. Many metal-poor halo stars are thought to have formed in low-mass satellite galaxies that were later accreted and disrupted by the growing Galaxy \citep[e.g.,][]{2021Santistevan,2021_Naidu}, while the orbital properties of many $r$-process-enhanced halo stars support such an ex situ origin \citep{2005Beers,2018Roederer,2020Holmbeck}. At higher metallicities, by contrast, the majority of stars formed within the main Galactic progenitor. The present-day distribution of r-process material therefore reflects enrichment occurring in both in situ and ex situ environments and preserves the combined imprint of nucleosynthesis, chemical mixing, and hierarchical galaxy assembly. Importantly, the present-day location of an r-process-enhanced star need not correspond to the environment in which its chemical signature was established.

The fossil record of neutron star mergers has implications beyond stellar populations. Their ejecta are incorporated into the interstellar and circumgalactic media before becoming part of subsequent generations of stars and planetary systems. Long-lived radioactive $r$-process isotopes inherited by rocky planets may influence their thermal evolution and potential habitability by modifying the internal heat budget available to sustain mantle convection and magnetic dynamos \citep{Nimmo2020,Boujibar2020,Labrosse2014,2026ApJ..1008..264T}. Mapping the distribution of $r$-process enrichment across the Milky Way therefore provides a way to investigate how the chemical histories of stellar populations shape the radioactive inventories potentially inherited by rocky planets \citep{2025ApJ...991L..39C}.

Motivated by the rapidly expanding inventory of Galactic $r$-process abundance measurements \citep[e.g.,][]{2024ApJS..274...39B}, we use the high-resolution cosmological simulation {\tt Eris} \citep{Guedes_2011} to reconstruct the Galactic fossil record of neutron star mergers. Building on the neutron star merger enrichment model introduced by \citet{Shen_2015}, we follow europium (Eu) through both the gaseous and stellar components of a
Milky Way-like galaxy and examine its present-day distribution across the bulge, disk, and stellar halo. \citet{Shen_2015} demonstrated that neutron star mergers can reproduce key features of the Galactic $r$-process abundance distribution, including the presence of strongly enriched stars at low metallicity despite the delay between star formation and merger.
Here we build on this framework to ask where merger-produced r-process material ultimately resides in the present-day Milky Way ($z = 0$) and which stellar populations preserve the clearest signatures of its enrichment history. Answering this question requires connecting the transport and mixing of merger ejecta to the formation and subsequent dynamical redistribution of the stars that inherit them.

We follow this fossil record across the full stellar metallicity range at $z=0$, distinguish in-situ and ex-situ stellar populations, trace representative stars back to their birth environments, and quantify how efficiently $r$-process material in the gaseous reservoir is ultimately incorporated into stars. This allows us to distinguish between where the majority of the Galactic $r$-process inventory resides and where the clearest fossil signatures of individual enrichment events are preserved. Finally, we follow this enrichment pathway to Sun-like stellar populations and the radioactive inventories potentially inherited by rocky planets.

The organization of the paper follows this enrichment pathway. We first describe the simulation and enrichment framework in Section~\ref{section:methods} and establish the underlying chemical structure of the simulated Milky Way in Section~\ref{section:chemicalstructure}. We then construct the Galactic inventory of $r$-process enrichment (Section~\ref{section:inventory}), distinguishing between the stellar populations that contain most of the $r$-process mass and those that preserve the strongest signatures of individual enrichment events. We examine the resulting signatures in the Galactic disk (Section~\ref{section:disk}) and trace selected stellar populations back to their birth environments (Section~\ref{section:fossil}) to determine how those signatures arise and are subsequently redistributed. We next follow the $r$-process material through the gaseous reservoir (Section~\ref{section:gas}), connecting its spatially extended injection to its retention, transport into the circumgalactic medium, and eventual incorporation into subsequent generations
of stars. Finally, we examine how the resulting abundance variations are inherited by Sun-like stars and their rocky planetary systems (Section~\ref{section:planets}). In this way, we trace the fossil record of neutron star mergers across scales, from their ejecta and its redistribution through an assembling galaxy to the stellar and planetary material in which their chemical signatures ultimately reside.

\section{Simulation and Analysis Framework}
\label{section:methods}

Reconstructing the Galactic fossil record of neutron star mergers requires connecting the dynamical assembly of the Milky Way and the chemical evolution of its interstellar medium to the delayed injection of heavy $r$-process elements. To accomplish this, we combine the cosmological simulation {\tt Eris} with the neutron star merger enrichment model developed by \citet{Shen_2015}. The simulation follows the hierarchical growth, star formation, feedback, and chemical evolution of a Milky Way analogue, while neutron star merger enrichment is incorporated in post-processing. Together, these provide a framework for tracing the production, transport, mixing, and eventual incorporation of heavy elements into successive generations of stars. In this section, we summarize the simulation, describe the implementation of neutron star merger enrichment, define the Galactic components used throughout our analysis, and introduce the stellar populations that constitute the Galactic fossil record.

\subsection{The {\tt Eris} Simulation}

Our analysis is based on {\tt Eris}, a high-resolution zoom-in cosmological simulation of the formation of a Milky Way analogue performed with the TreeSPH code {\sc Gasoline} \citep{Wadsley_2004,Guedes_2011}. Beginning from cosmological initial conditions, the simulation follows the hierarchical assembly of the Galaxy while self-consistently modeling gas accretion, star formation, stellar feedback, and chemical enrichment. By $z=0$, {\tt Eris} forms a late-type spiral galaxy whose stellar mass, rotation curve, and structural properties closely resemble those of the Milky Way, making it an ideal laboratory for studying the origin and transport of heavy elements in a realistic Galactic environment.

Star formation occurs in cold, dense gas following a Schmidt law, with the local star formation rate proportional to $\rho_{\rm gas}^{3/2}$, where $\rho_{\rm{gas}}$ is the gas density, producing stellar particles that each represent a simple stellar population drawn from a \citet{1993Kroupa} initial mass function. The original {\tt Eris} calculation follows chemical enrichment from stellar evolution through core-collapse supernovae, Type Ia supernovae, and stellar mass loss using the prescriptions of \citet{2006Stinson} and \citet{1996Raiteri}. Core-collapse supernovae inject oxygen (O) and iron (Fe) according to the nucleosynthetic yields of \citet{Woosley_1995}, while each Type Ia supernova contributes fixed O and Fe yields following \citet{1986Thielemann}. Stellar winds return enriched gas to the interstellar medium according to \citet{1987Weidemann}, with the returned material inheriting the metallicity of the parent stellar population \citep{1994Kennicutt}. Owing to the short lifetimes of massive stars, core-collapse supernovae dominate the early production of $\alpha$ elements and also contribute substantially to the early Fe inventory \citep{2006NuPhA.777..424N}. The delayed contribution from Type Ia supernovae subsequently becomes increasingly important for Fe enrichment and drives the evolution of [$\alpha$/Fe] toward lower values at higher metallicities \citep{1999ApJS..125..439I}. These prompt and delayed supernova channels establish the O and Fe abundance patterns that provide the chemical reference frame against which the separately calculated neutron star merger enrichment is interpreted. 

A key strength of {\tt Eris} for the present analysis is that chemical enrichment occurs within a dynamically evolving and spatially structured interstellar medium. Stellar feedback drives galactic winds, fountains, and recycled gas accretion that redistribute metals throughout the interstellar and circumgalactic media, while cosmological gas inflows, satellite accretion, and hierarchical growth provide additional channels for chemical transport \citep{Guedes_2011}. Mixing below the numerical resolution, however, cannot be followed directly. Following \citet{Shen_2015}, newly formed star particles therefore inherit the mass-weighted abundances of neighboring gas particles, providing an effective description of unresolved chemical mixing. Crucially, this mixing prescription was calibrated to reproduce the observed dispersion of [$\alpha$/Fe] as a function of metallicity as shown in their \citep[][Figure 3]{Shen_2015}. Because the calculation adopts fixed nucleosynthetic yields, much of the resulting spatial and star-to-star variation in [$\alpha$/Fe] is generated by the transport, recycling, and mixing of chemically enriched gas rather than by variations in the underlying stellar yields. The resulting O and Fe distributions therefore provide an independent reference against which the spatial distribution and dispersion of $r$-process elements (e.g. Eu) can be interpreted \citep[e.g.,][]{2018Naiman,2018MNRAS.474.2194E}. The neutron star merger model of \citet{Shen_2015} incorporates delayed
$r$-process enrichment into this calibrated chemical evolution framework in
post-processing, as described below.

\subsection{Neutron Star Merger Enrichment}

The original {\tt Eris} simulation follows the enrichment of O and Fe through core-collapse and Type Ia supernovae but does not explicitly include neutron star mergers. 

We therefore adopt the post-processing enrichment model developed by \citet{Shen_2015}, which introduces Eu as a tracer of $r$-process material produced by neutron star mergers while preserving the underlying dynamical evolution, star formation history, and chemical evolution of the simulation. Although Eu is not exclusively produced by $r$-process nucleosynthesis, the majority of its solar abundance is attributed to the $r$-process \citep{2008Sneden, 2021Cowan}. We use Eu to trace the distribution of merger-produced
$r$-process material throughout the Galaxy. Following \citet{Shen_2015}, we adopt the Eu mass fraction inferred from the solar-system $r$-process abundance pattern \citep{2008Sneden}, $M_{\rm Eu}/M_{\rm rp} = 9.3 \times 10^{-4}$, to convert the simulated Eu inventory into an equivalent total $r$-process inventory. This conversion assumes that the relative abundances of $r$-process elements follow the adopted solar $r$-process pattern. Because the mass and energy injected by neutron star mergers are small compared with those governing the global evolution of the interstellar medium, their chemical enrichment can be treated in post-processing without altering the underlying galaxy formation calculation.

The neutron star merger rate is assumed to follow the convolution of the star formation history with a delay-time distribution,

\begin{equation}
R(t)=A\int_{t_{\rm cut}}^{t_H}
\dot M_*(t-\tau)P(\tau)\,d\tau,
\end{equation}

where $\dot M_*$ is the star formation rate, $P(\tau)$ is the delay-time distribution, $t_{\rm cut}=100$ Myr is the minimum merger delay, and $A$ is chosen to reproduce the total number of merger events required to match the present-day Galactic Eu abundance. \citet{Shen_2015} adopts:

\begin{equation}
P(\tau)\propto \tau^{-1},
\qquad
\tau\ge t_{\rm cut},
\end{equation}
which is broadly consistent with binary population synthesis studies and observational constraints on compact-object mergers \citep{1999Bloom,Dominik2012,2014Behroozi,Kasen2017}.

Each neutron star merger is assumed to eject $0.05\,M_\odot$ of $r$-process material, with an Eu mass fraction of $9.3\times10^{-4}$ derived from the solar $r$-process abundance pattern, corresponding to $4.65\times10^{-5}\,M_\odot$ of Eu per event \citep{Shen_2015,2008Sneden}. Following \citet{Shen_2015}, the merger-rate normalization is calibrated to reproduce the solar abundance ratio [Eu/O] in the simulated Galaxy at $z=0$. This prescription yields a cumulative total of $3.76\times10^5$ neutron star mergers over the simulated Galactic history, corresponding to an integrated production of $1.88\times10^4\,M_\odot$ of $r$-process material and $17.48\,M_\odot$ of Eu.

Averaged over the simulated Galactic history, the corresponding $r$-process production rate is
\begin{equation}
\left\langle\dot{M}_{\rm rp}\right\rangle
\approx 1.38\times10^{-6}\,
M_\odot\,{\rm yr}^{-1}.
\end{equation}
This time-averaged rate is consistent with independent estimates inferred from Galactic chemical evolution, neutron star merger observations, and nucleosynthetic arguments \citep{Cote2018,2018Hotokezaka,2018Macias,2023Kolborg}. Individual mergers are assigned to stellar particles drawn from the underlying stellar distribution, and their ejecta are deposited into the surrounding gas using the same SPH kernel employed for supernova enrichment.

The enrichment model makes several simplifying assumptions that are important for interpreting the results. In particular, neutron star binaries are not assigned natal kicks in the post-processing calculation. Their merger locations therefore reflect the spatial distribution and dynamical evolution of their parent stellar populations over the adopted delay times, without additional displacements associated with binary kicks. Consequently, enrichment of the circumgalactic medium in the present model arises from the locations of delayed merger events and the subsequent transport of their ejecta by galactic gas flows. Natal kicks could redistribute merger sites to larger galactocentric distances or even beyond the host galaxy, potentially changing both the spatial distribution of $r$-process material and the fraction subsequently incorporated into stars. Accounting for these effects would be an important extension of the present model \citep{Shen_2015}.

Once deposited, the $r$-process material is treated as a passive chemical tracer and follows the subsequent hydrodynamic evolution of the gas. Newly formed stars inherit the locally mixed gas abundances using the same prescription adopted for the other chemical species. In addition, a low-metallicity floor is imposed to approximate unresolved enrichment from Population III stars during the earliest stages of galaxy formation \citep{Shen_2015}. These assumptions are most relevant for interpreting the earliest and most metal-poor stellar populations and should be kept in mind when comparing the predicted $r$-process fossil record with observations.

The combination of the cosmological evolution of {\tt Eris}, the calibrated O and Fe enrichment model, and the delayed injection of Eu from neutron star mergers provides the framework used throughout this paper to interpret the Galactic fossil record of $r$-process nucleosynthesis. By following the redistribution of merger-produced material through the gaseous and stellar components, we can examine how $r$-process enrichment is partitioned between material incorporated into stars and material remaining in the gas phase. Galactic outflows can further transport enriched gas into the circumgalactic and intergalactic media, extending the chemical influence of neutron star mergers beyond the stellar populations of the host galaxy. This framework therefore allows us to connect the present-day stellar $r$-process inventory to the broader redistribution of merger ejecta across galactic and intergalactic environments.

\subsection{Definition of Galactic Components}

The present-day Milky Way contains stellar populations that formed under markedly different physical conditions and therefore preserve distinct records of Galactic chemical evolution. To examine how the signatures of neutron star mergers vary across these environments, we partition the stellar distribution of {\tt Eris} into four major Galactic components: the bulge, disk, inner halo, and outer halo. This decomposition allows us to connect the spatial distribution of $r$-process enrichment to the assembly history of the Galaxy.

Following the structural decomposition of \citet{Pillepich_2015}, we define the Galactic coordinate system using the total stellar angular momentum within the central 10\,kpc, with the $z$-axis aligned with the disk rotation. Cylindrical coordinates $(R,z)$ and spherical radius $r$ are then used to classify stellar particles according to their present-day spatial distribution.

\begin{figure*}
	\centering
    \includegraphics[width = .7\textwidth]{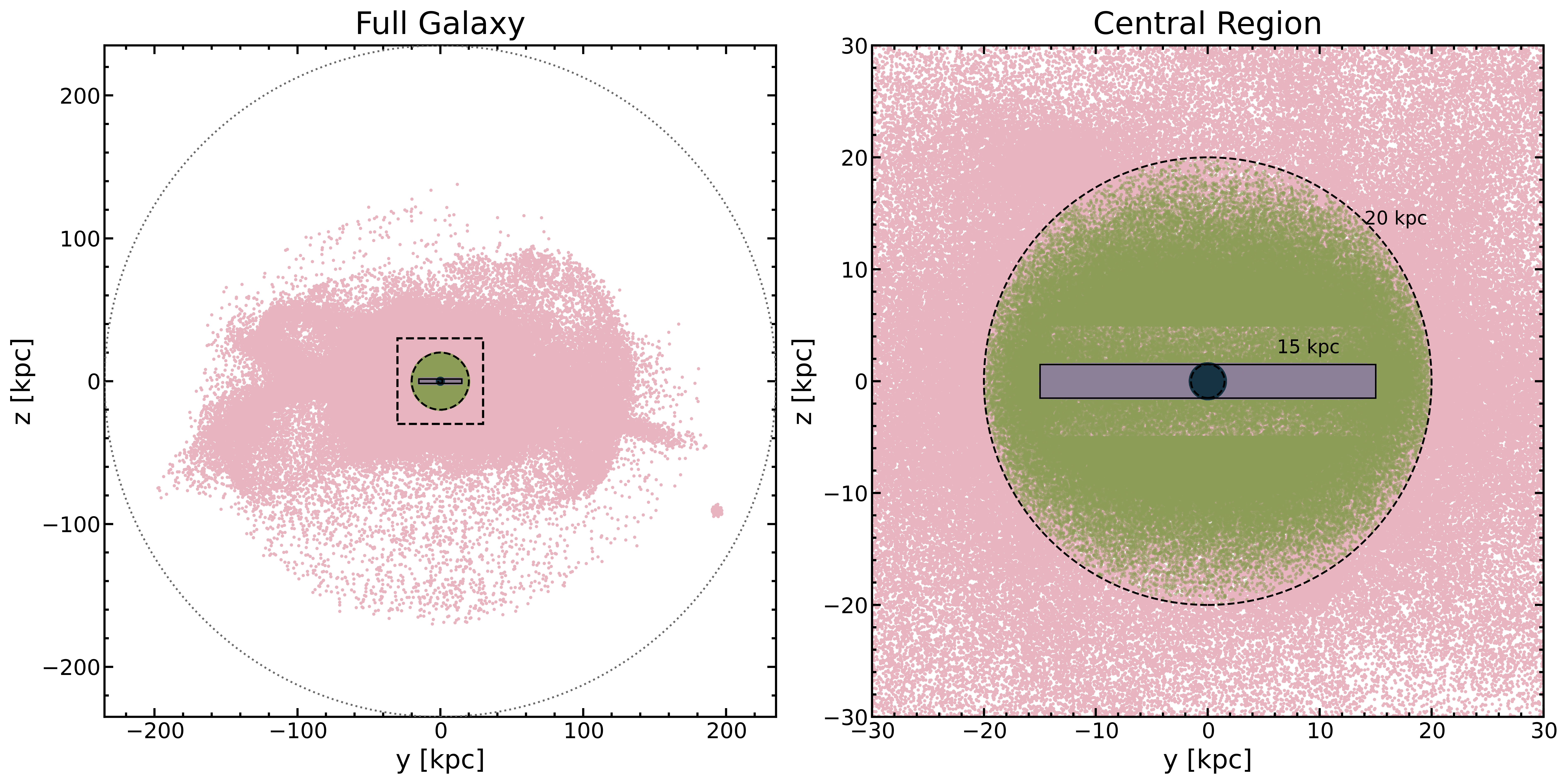}
\caption{
Structural decomposition of the simulated Milky Way at $z=0$ used throughout this work: the bulge (navy), disk (purple), inner halo (green), and outer halo (pink). The right panel provides a zoom of the central regions highlighted by the dashed square shown on the left panel, highlighting the spatial separation between the bulge, disk, and inner halo. This decomposition forms the basis for our analysis of how the fossil record of neutron star mergers varies across the principal stellar components of the Galaxy.
}
\label{figure:eris_structure}
\end{figure*}

The bulge is defined as the central stellar population within $r<1.5$\,kpc. The stellar disk consists of stars satisfying $R<15$\,kpc and $|z|<1.5$\,kpc that are not assigned to the bulge. Following \citet{Pillepich_2015}, we exclude a transition region surrounding the disk, defined by $R<15$\,kpc and $1.5<|z|<5$\,kpc. The remaining stars outside the bulge and disk are classified as belonging to the inner halo ($r<20$\,kpc) or outer halo ($20<r\leq235$\,kpc). These definitions provide mutually exclusive stellar components, with the transition region excluded from the analysis. Figure~\ref{figure:eris_structure} illustrates the resulting structural decomposition.

These structural components sample stellar populations with different formation histories and enrichment pathways. Stars presently residing in the bulge and disk are expected to be more strongly associated with formation in the main Galactic progenitor, whereas the stellar halo contains a larger contribution from disrupted satellites and accreted systems. We quantify these differences directly in Section~\ref{section:inventory}. Importantly, the structural decomposition describes where a star resides at $z=0$ and does not uniquely specify where it formed. This distinction becomes essential when we reconstruct the birth environments of present-day halo stars in Section~\ref{section:fossil}.

\subsection{Stellar Populations}

The present-day stellar populations of the Milky Way preserve complementary information about both the assembly history of the Galaxy and its chemical evolution. To reconstruct the fossil record of neutron star mergers, we characterize each star according to both its formation origin and its level of $r$-process enrichment. Together, these classifications allow us to distinguish signatures imprinted by hierarchical galaxy assembly from those arising from the local chemical evolution of the interstellar medium.

Following \citet{Pillepich_2015}, stellar particles are classified as \emph{in situ} if they formed within the main progenitor of the Galaxy and as \emph{ex situ} if they originated in satellite galaxies that were subsequently accreted through hierarchical assembly. This distinction allows us to quantify how stars formed in the main Galactic progenitor and in subsequently accreted satellites contribute to the
present-day Galactic $r$-process inventory. Because dwarf galaxies experience different star formation histories, chemical enrichment timescales, and merger histories than the main Galaxy, comparing the in situ and ex situ populations offers a powerful probe of how neutron star mergers enriched distinct Galactic environments.

To quantify the level of $r$-process enrichment, we adopt the [Eu/Fe] thresholds commonly used to distinguish chemically normal, r-I, and r-II stars in observational studies of metal-poor stellar populations \citep{Christlieb_2004,Hansen_2017,2005Beers}. These classifications are particularly useful for the present analysis because Eu directly traces the neutron star merger enrichment implemented in the simulation. Observational classifications also use abundance ratios such as [Ba/Eu] to distinguish $r$-process-dominated material from contributions associated with $s$-process nucleosynthesis. Since the present enrichment model does not include an independent $s$-process contribution, such a distinction cannot be meaningfully applied to the simulated stellar populations. We therefore classify stars according to their Eu enhancement alone.
Following \citet{Christlieb_2004,Hansen_2017,2005Beers}, stars with

\[
[{\rm Eu/Fe}] < +0.3
\]
are referred to throughout this work as chemically \emph{normal} with respect to $r$-process enrichment, stars with
\[
+0.3 \leq [{\rm Eu/Fe}] < +1.0
\]
are classified as \emph{r-I}, and stars with
\[
[{\rm Eu/Fe}] \geq +1.0
\]

are classified as \emph{r-II}. These categories allow us to distinguish the bulk stellar population from progressively more strongly $r$-process-enhanced stars and provide a direct connection between the simulated populations and the observational census of $r$-process enrichment in the Milky Way, while recognizing that the full observational classification requires additional abundance information.

Throughout this work, each stellar particle is therefore characterized by three complementary pieces of information: its present-day Galactic component, whether it formed \emph{in situ} or \emph{ex situ}, and its level of $r$-process enhancement. Together, these classifications allow us to separate where stars reside today from where they formed and from the chemical conditions they inherited at birth. This distinction provides the framework for reconstructing how nucleosynthesis, chemical transport, and hierarchical assembly jointly produced the present-day Galactic fossil record of neutron star mergers.

\begin{figure}[h!]
\centering
    \includegraphics[width=0.45\textwidth]{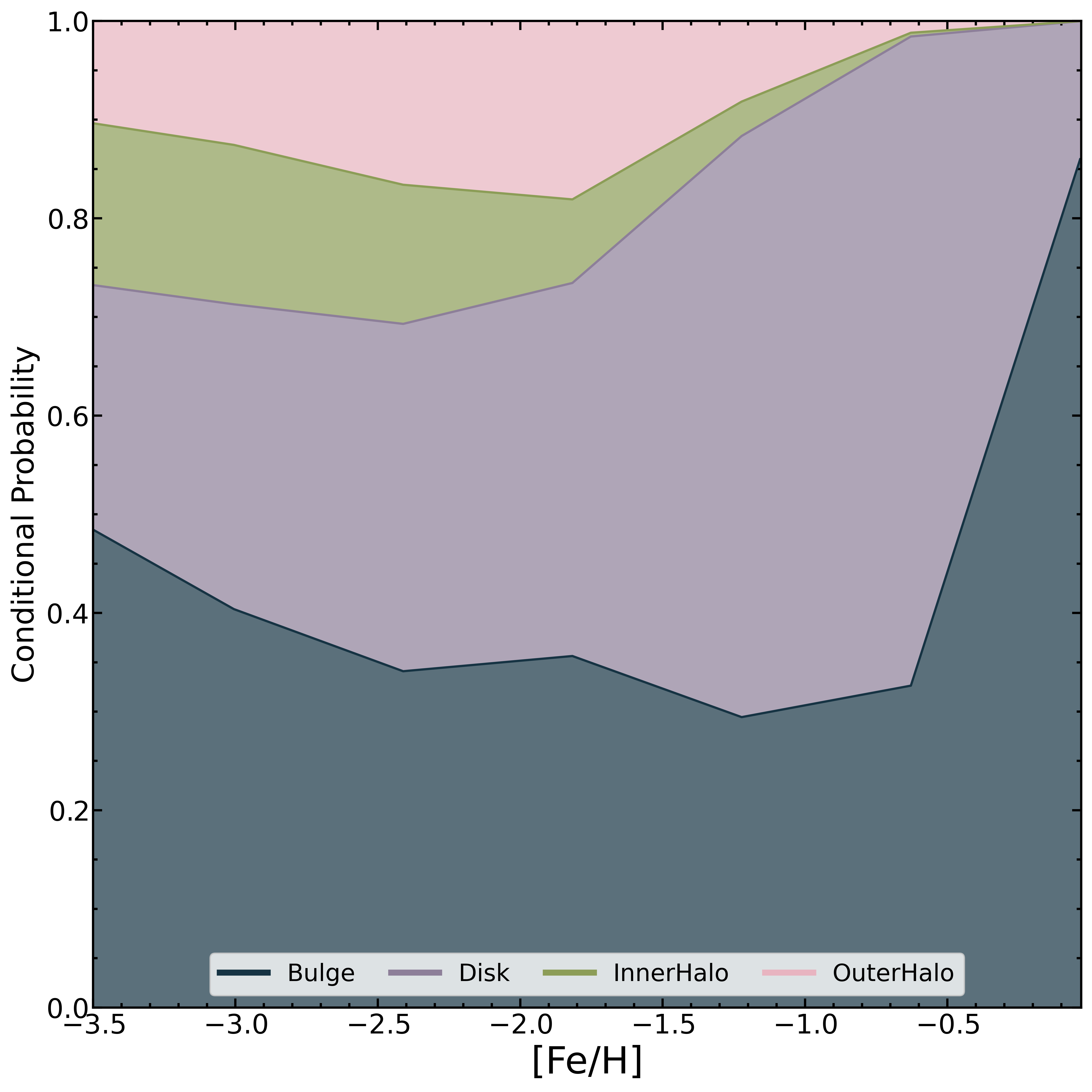}

\caption{
Conditional probability that a star belongs to the bulge, disk, inner halo, or outer halo as a function of Fe abundance at $z=0$. Within each metallicity bin, we show the fraction of stellar particles residing in each Galactic component normalized to the combined number of stellar particles across the four regions excluding the transition region described in Section~\ref{section:methods}. The bulge and disk dominate at moderate and high metallicity, whereas the relative contribution of the stellar halo increases toward lower [Fe/H], with the outer halo becoming most prominent among the lowest-metallicity populations. The substantial overlap in metallicity between components demonstrates that metallicity alone does not uniquely determine present-day Galactic location. This chemical stratification provides the reference structure for interpreting the distribution of $r$-process enrichment in Section~\ref{section:inventory}.
}
  	\label{figure:fractional_likelihood}
\end{figure}

\section{The Chemical Structure of the Milky Way}
\label{section:chemicalstructure}

Before examining the Galactic distribution of $r$-process material, we first establish the underlying chemical structure of the simulated Milky Way. Fe provides a natural reference because its abundance records the cumulative contributions of both core-collapse and Type Ia supernovae over the history of the Galaxy. The present-day distribution of [Fe/H] therefore reflects the combined effects of star formation, chemical enrichment, gas transport, and hierarchical assembly, providing a baseline against which the delayed enrichment from neutron star mergers can be interpreted.

To quantify how stellar populations of different metallicities are distributed throughout the Galaxy, we compute the conditional probability that a star with a given Fe abundance resides in each of the four Galactic components defined in Section~\ref{section:methods}. For each metallicity bin, this probability is calculated as the number of stellar particles in a given component divided by the total number of stellar particles in that bin across the four selected components, excluding the transition region. Figure~\ref{figure:fractional_likelihood}
shows these fractional contributions as a function of [Fe/H]. Unlike a conventional metallicity distribution function, which describes the metallicity distribution within a specified Galactic component, this representation instead asks where stars of a given metallicity are most likely to reside at the present epoch.

The Galactic components exhibit clear differences in their contributions across [Fe/H] while maintaining substantial overlap in metallicity. The bulge (navy) contributes over a broad range of [Fe/H] and becomes increasingly prominent toward near-solar and supersolar metallicities, consistent with the substantial chemical enrichment experienced by the central regions of the Galaxy. Observed Galactic bulge populations similarly span a broad range of metallicities and ages \citep{2020Sit,2020Hasselquist,2026RAA....26f5004N}, emphasizing that neither quantity alone uniquely encodes their formation history.

The stellar disk (purple) contributes strongly at intermediate and higher metallicities. Because the disk is dominated by stars formed \emph{in situ} \citep{Pillepich_2015}, its prominence in this regime reflects the extended star formation and chemical enrichment history of the main Galactic progenitor. The large contributions of the bulge and disk at moderate and high metallicity therefore reflect both their large stellar masses and their sustained chemical enrichment during Galactic assembly.

In contrast, the relative contributions of the inner (green) and outer halo (pink) increase toward lower metallicities. These components contain substantial contributions from stars formed in lower-mass satellite galaxies that experienced different, and generally less extended, chemical enrichment histories before being incorporated into the Milky Way through hierarchical assembly \citep{Pillepich_2015,2021Santistevan,2021_Naidu}. The increasing halo contribution below $\mathrm{[Fe/H]}\approx-2$ is therefore consistent with the growing importance of accreted stellar populations in the low-metallicity Galactic fossil record, a connection we quantify directly in Section~\ref{section:inventory}. 

The substantial overlap among the Galactic components is equally important: metallicity alone does not uniquely determine either a star's present-day location or its formation environment. Instead, Figure~\ref{figure:fractional_likelihood} establishes a statistical connection between chemical enrichment and Galactic structure: progressively lower-metallicity stars are increasingly associated with the stellar halo and, as we show below, with stars formed \emph{ex situ}. This chemical structure provides the reference frame for interpreting the $r$-process fossil record. We now ask how neutron star merger products are partitioned among these populations and, critically, whether the components containing most of the total $r$-process mass are also those that preserve the strongest signatures of individual enrichment events.

\section{The Galactic Inventory of $r$-Process Enrichment}

\label{section:inventory}

\begin{figure}[h!]
 \centering
	\includegraphics[width=0.45\textwidth]{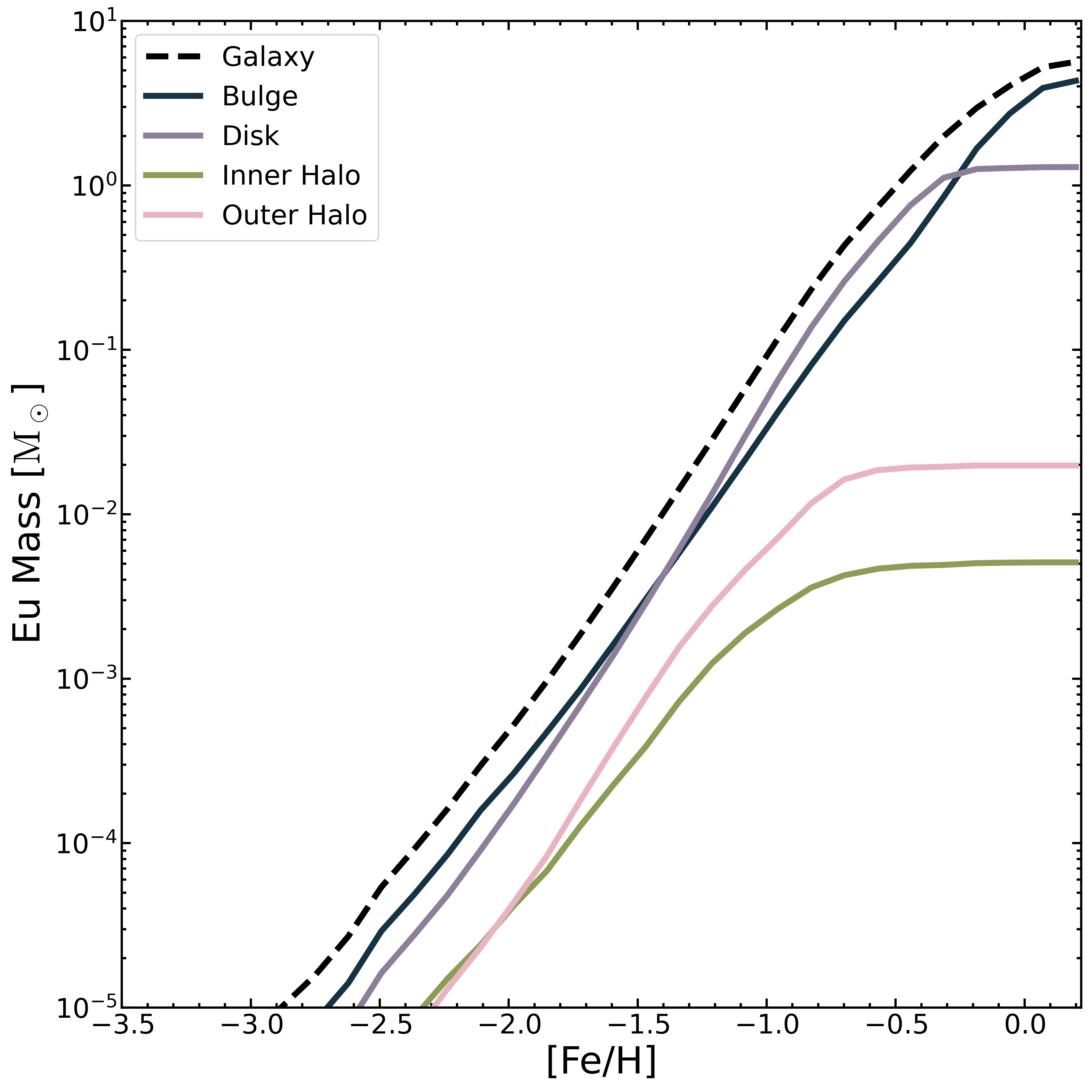}
  
    \caption{
    Cumulative stellar inventory of Eu mass as a function of metallicity for the bulge, disk, inner halo, outer halo, and the Galaxy as a whole. Each curve gives the total Eu mass locked into stars below a given [Fe/H]. The cumulative contributions demonstrate that the bulge and disk contain most of the Galactic stellar Eu inventory, whereas the inner and outer halo contribute substantially smaller amounts.
}
  	\label{figure:cumulative_rprocess}
\end{figure}

Having established the underlying chemical structure of the simulated Milky Way, we now examine how the products of neutron star mergers are distributed among its principal stellar populations. Two complementary measures are important for interpreting the Galactic fossil record: the fraction of the total stellar $r$-process inventory contained in each Galactic component and the incidence of strong relative $r$-process enhancement among its stellar populations. These measures need not follow the same distribution, since the total mass of enriched material depends on both the stellar mass of a component and the chemical composition of its stars.

\subsection{The Stellar $r$-Process Inventory}

To quantify where the products of neutron star mergers ultimately reside, we compute the cumulative mass of Eu locked into stars as a function of metallicity for each of the major Galactic components. Figure~\ref{figure:cumulative_rprocess} shows how this inventory builds as progressively more metal-rich stellar populations are included.

Integrating over the stellar population of {\tt Eris}, excluding the transition region, we find $5.65\,M_\odot$ of Eu locked into stars at $z=0$. As described in Section 2.2, the
enrichment model of \citet{Shen_2015} uses Eu as a tracer of neutron star merger nucleosynthesis. Adopting the fixed Eu mass fraction $M_{\rm Eu}/M_{\rm rp}=9.3\times10^{-4}$, based on the solar $r$-process abundance pattern \citep{2008Sneden}, gives a conversion factor $M_{\rm rp}/M_{\rm Eu}=1075.27$. The resulting equivalent total $r$-process inventory locked into the selected stellar populations is $6.07\times10^3\,M_\odot$.

We also estimate the inventory of heavy $r$-process elements ($56\leq Z\leq92$) using the solar abundance pattern of \citet{2009Asplund} and the $r$- and $s$-process decomposition of \citet{2008Sneden}. Summing the inferred $r$-process contributions over this elemental range gives $M_{\rm heavy-rp}/M_{\rm Eu}=78.13$, corresponding to $441.1\,M_\odot$ of heavy $r$-process material locked into stars. The distinction between these two inventories arises from their different definitions: the first follows the total $r$-process yield prescription adopted in the merger enrichment model, whereas the second is restricted to the heavy-element contribution inferred from the solar abundance pattern.

The corresponding solar mass fraction of heavy $r$-process material is $2.88\times10^{-8}$. For comparison, \citet{2026MAYA} obtain $3.18\times10^{-8}$ for elements with $Z\geq56$, adopting the solar abundances of \citet{2025SSRv..221...23L} and the $r$- and $s$-process fractions of \citet{2008Sneden}. The agreement provides a useful measure of the consistency of the adopted solar abundance prescriptions, although the two calculations employ slightly different elemental ranges.

Because both conversions assume fixed abundance patterns, the relative contributions of the bulge, disk, and halo are unchanged whether expressed in Eu, total $r$-process mass, or heavy $r$-process mass. We therefore characterize the fractional contribution of each Galactic component to the selected stellar Eu inventory as

\begin{equation}
f_{{\rm Eu},i} =
\frac{M_{{\rm Eu},i}}
{\sum_j M_{{\rm Eu},j}},
\end{equation}

where $M_{{\rm Eu},i}$ is the Eu mass locked into stars in Galactic component $i$. The denominator is summed over the four selected Galactic components, excluding the transition region. This quantity describes how the present-day stellar Eu inventory is distributed among Galactic components, rather than the fraction of all merger-produced material retained in stars.

The bulk of the Galactic stellar Eu inventory resides in the bulge and disk, which together contain 99.56\% of the total. The bulge accounts for 76.67\% of the stellar Eu mass, followed by
the disk with 22.89\%. By comparison, the inner and outer halo contribute only 0.09\% and 0.35\%, respectively. The integrated inventory is therefore strongly concentrated in the Galaxy's dominant stellar components.

This distribution reflects the cumulative incorporation of merger-produced material into successive generations of stars over Galactic history. The stellar Eu inventory depends on both the amount of stellar mass assembled in each component and the enrichment inherited by those stars. Consequently, a component containing a large fraction of the Galactic Eu inventory need not have experienced the strongest relative $r$-process enrichment. The cumulative distributions in Figure~\ref{figure:cumulative_rprocess} also show how the contribution of stellar populations to the present-day inventory changes with metallicity, connecting the retained $r$-process material to the chemical evolution of the Galaxy.

The comparatively small Eu inventories of the inner and outer halo do not diminish their importance for understanding $r$-process nucleosynthesis. Metal-poor halo stars can preserve large relative abundance enhancements associated with localized enrichment in their progenitor environments, providing important observational constraints on the origin of the $r$-process
\citep[e.g.,][]{2004CowanThielmann,Frebel2007,2018Macias,2022ApJ...936...84R}. We therefore turn from the integrated inventory to the incidence of strongly Eu-enhanced stars and its relationship to hierarchical assembly.

\subsection{$r$-Process Enhancement and Hierarchical Assembly}

\begin{figure*}
    \centering
    \includegraphics[width =0.7 \textwidth]{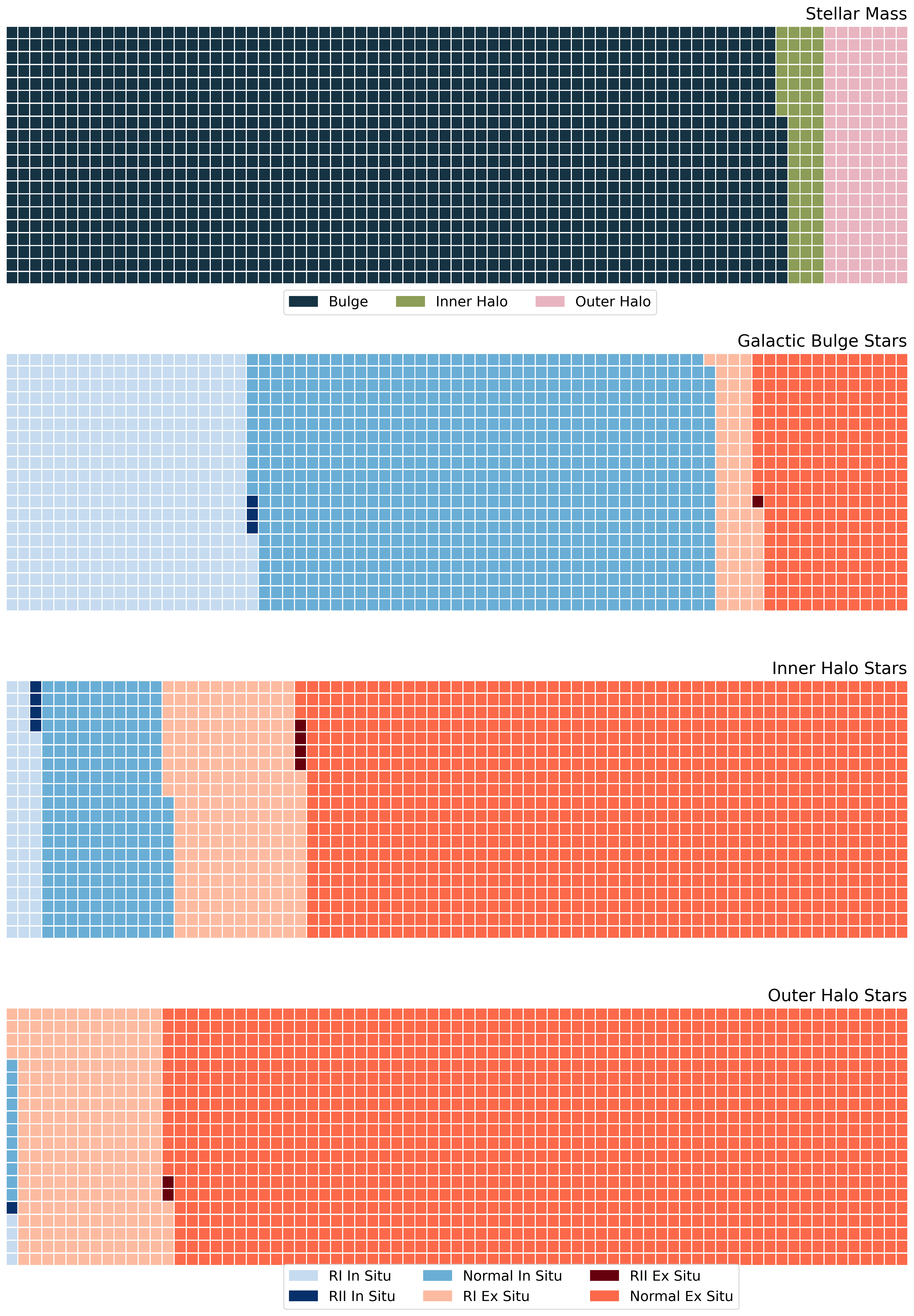}
    \caption{
    Stellar demographics of the simulated Milky Way separated by Galactic component, $r$-process enhancement, and formation origin. The top row shows the distribution of stellar mass among the Galactic components. Subsequent rows distinguish normal, r-I, and r-II populations and their \emph{in situ} and \emph{ex situ} contributions. Strong $r$-process enhancement remains uncommon in all components, with the largest r-II fraction occurring in the inner halo. In contrast, the contribution from \emph{ex situ} stellar populations increases sharply from the bulge to the outer halo. These distinct trends illustrate that the incidence of strong $r$-process enhancement does not simply follow the fraction of accreted stars.
    }
    \label{figure:waffle_chart}
\end{figure*}

While the integrated $r$-process inventory identifies where merger-produced material is retained in stars, the relative abundances of stellar populations provide a complementary record of the enrichment environments in which they formed. Table~\ref{table:rprocess_inventory} and Figure~\ref{figure:waffle_chart} examine the stellar populations of the bulge, disk, inner halo, and outer halo according to their degree of Eu enhancement and whether they formed \emph{in situ} or \emph{ex situ}.

To distinguish the stellar mass associated with Eu enrichment from the distribution of Eu mass itself, we define

\begin{equation}
f_{\star,{\rm Eu},i} =
\frac{M_{\star,{\rm Eu}>0,i}}
{M_{\star,{\rm Galaxy}}},
\end{equation}

where $M_{\star,{\rm Eu}>0,i}$ is the total mass of stellar particles with recorded Eu enrichment in component $i$, and $M_{\star,{\rm Galaxy}}$ is the total stellar mass across the four selected Galactic components, including particles without recorded Eu enrichment and excluding the transition region. Unlike the Eu inventory fraction $f_{{\rm Eu},i}$ defined above, this quantity measures the contribution of Eu-bearing stellar populations to the total Galactic stellar mass rather than the mass of Eu they contain. The normal, r-I, and r-II fractions are instead normalized to the Eu-bearing stellar mass within each component.

\begin{table*}
\centering
\caption{
Stellar mass, Eu enrichment, formation origin, and enrichment demographics of the simulated Milky Way. The quantity $f_{\star,{\rm Eu},i}$ gives the mass of Eu-bearing stellar particles in each component divided by the total selected Galactic stellar mass, including particles without recorded Eu enrichment. The quantity $f_{{\rm Eu},i}$ gives the fraction of the total stellar Eu inventory contained in each component. Both quantities exclude the transition region. The \emph{in situ} fraction gives the proportion of stellar mass in each component formed within the main Galactic progenitor. The normal, r-I, and r-II columns give the fractions of Eu-bearing stellar mass in each enrichment class within the corresponding component.
}

\begin{tabular}{lccccccc}
\hline
Region & Stellar Mass & $f_{\star,{\rm Eu},i}$
& $f_{{\rm Eu},i}$ & In situ
& Normal & r-I & r-II \\
\hline
Bulge
& $1.52\times10^{10}\,M_\odot$
& 26.86\%
& 76.67\%
& 76.36\%
& 68.19\% & 31.63\% & 0.18\% \\

Disk
& $1.88\times10^{10}\,M_\odot$
& 24.90\%
& 22.89\%
& 77.19\%
& 89.85\% & 10.10\% & 0.05\% \\

Inner Halo
& $7.80\times10^{8}\,M_\odot$
& 0.31\%
& 0.09\%
& 25.29\%
& 81.07\% & 18.47\% & 0.46\% \\

Outer Halo
& $1.67\times10^{9}\,M_\odot$
& 0.92\%
& 0.35\%
& 2.40\%
& 83.07\% & 16.82\% & 0.11\% \\
\hline
\end{tabular}
\label{table:rprocess_inventory}
\end{table*}

The majority of Eu-bearing stellar mass in each Galactic component belongs to the normal enrichment category, indicating that strong relative Eu enhancement is uncommon even in a galaxy containing a substantial integrated $r$-process inventory. Nevertheless, the distribution of strongly enriched populations differs considerably among Galactic components. The r-II fraction is 0.18\% in the bulge and only 0.05\% in the disk, compared with 0.46\% in the inner halo and 0.11\% in the outer halo. The inner halo therefore contains the largest proportion of strongly Eu-enhanced stellar mass among its Eu-bearing population, despite contributing only 0.09\% of the total stellar Eu inventory. This contrast illustrates how the integrated abundance of $r$-process material and the incidence of strong relative enrichment trace different aspects of Galactic chemical evolution.

The formation histories reveal a different pattern. The fraction of stars formed \emph{in situ} is 76.36\% in the bulge and 77.19\% in the disk, but declines to 25.29\% in the inner halo and only 2.40\% in the outer halo \citep{Pillepich_2015}. Thus, although the outer halo is overwhelmingly assembled from accreted stellar populations, its r-II fraction is substantially lower than that of the inner halo. The increasing importance of \emph{ex situ} populations toward the Galactic outskirts is therefore not accompanied by a corresponding increase in the incidence of strong Eu enhancement.

This distinction suggests that hierarchical assembly determines which stellar populations are brought into the present-day halo, while their inherited chemical signatures depend on the enrichment histories of their progenitor systems. In particular, the production of strongly Eu-enhanced stars depends on when neutron star mergers occur relative to star formation, how their ejecta are retained and mixed within the available gas, and whether subsequent generations of stars form from that enriched material. Accretion can then redistribute these chemically distinct populations throughout the Galactic halo. This interpretation is consistent with the picture in which strongly $r$-process-enhanced halo stars can originate in lower-mass progenitor galaxies subsequently accreted by the Milky Way\citep{2018Macias,2021Santistevan,2021_Naidu}.

The correspondence between formation origin and chemical enrichment is therefore statistical rather than absolute. The present-day location of an enriched star does not uniquely identify either its birth environment or the location of the neutron star merger responsible for its enrichment. Moreover, even the predominantly accreted outer halo contains a small population of stars formed within the main Galactic progenitor. We return to these \emph{in situ} halo stars in Section~\ref{section:fossil}, where we trace representative stellar particles back to their birth environments and examine how their chemical signatures were established and subsequently redistributed during Galactic assembly.

\subsection{The Present-Day Distribution of $r$-Process-Enhanced Stars}

The preceding analysis demonstrates that the distribution of the Galactic $r$-process inventory differs from the incidence of strong relative enrichment among stellar populations. A further complication arises because the present-day location of an $r$-process-enhanced star need not correspond to the environment in which its chemical signature was established.

\begin{figure}[h!]
    \centering
    \includegraphics[width=0.5\textwidth]{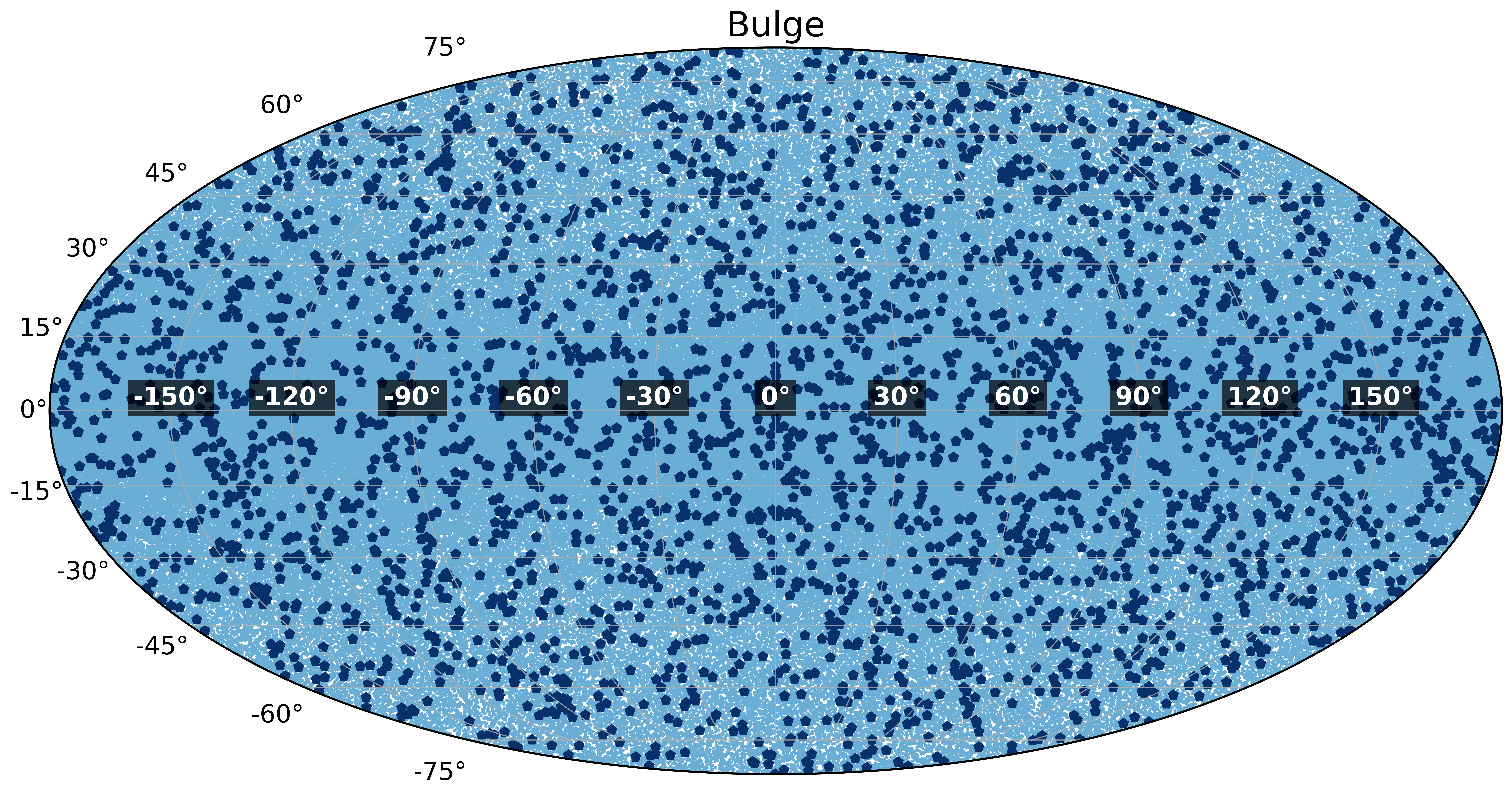}
   \includegraphics[width=0.5\textwidth]{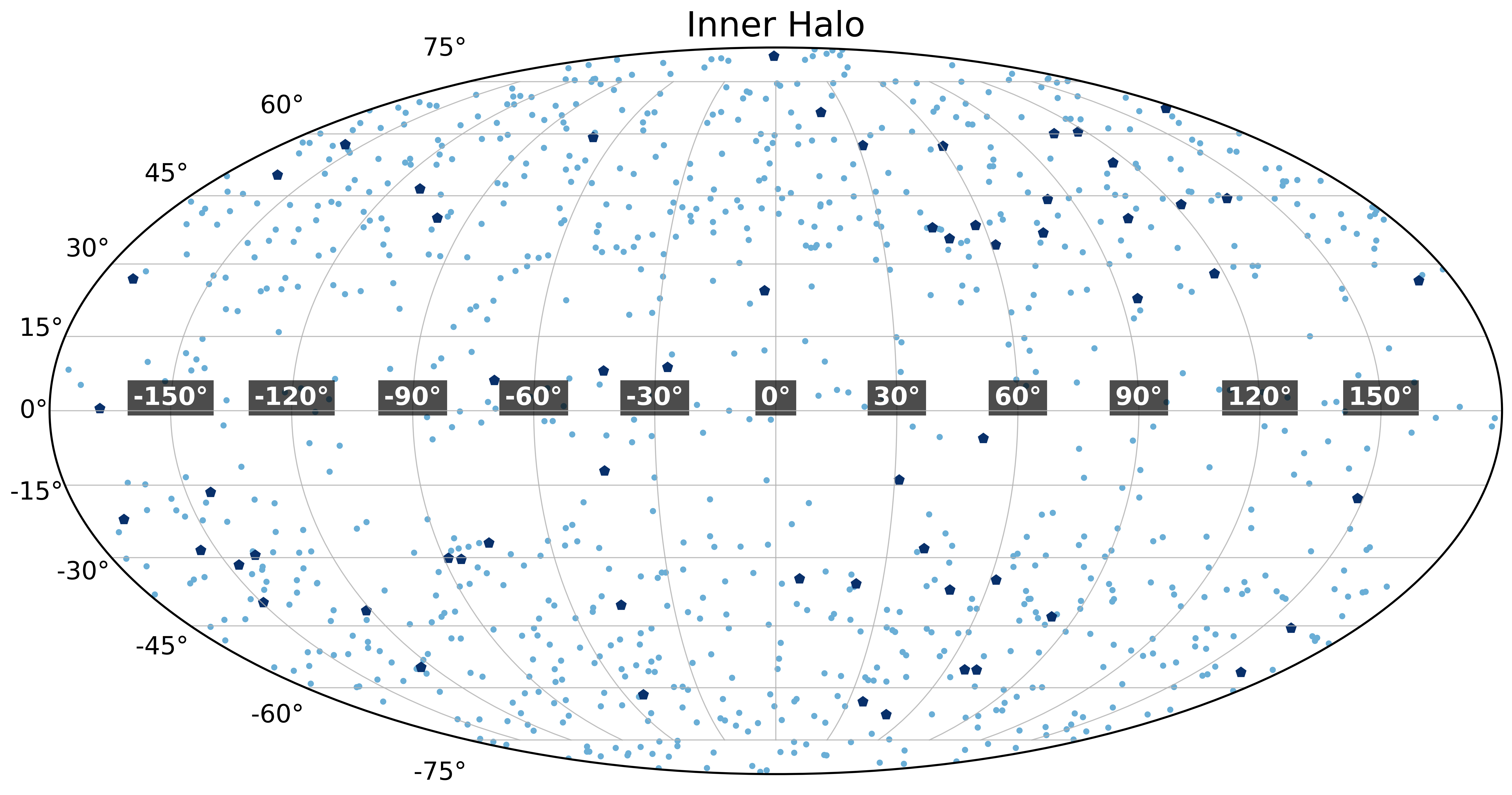}
    \includegraphics[width=0.5\textwidth]{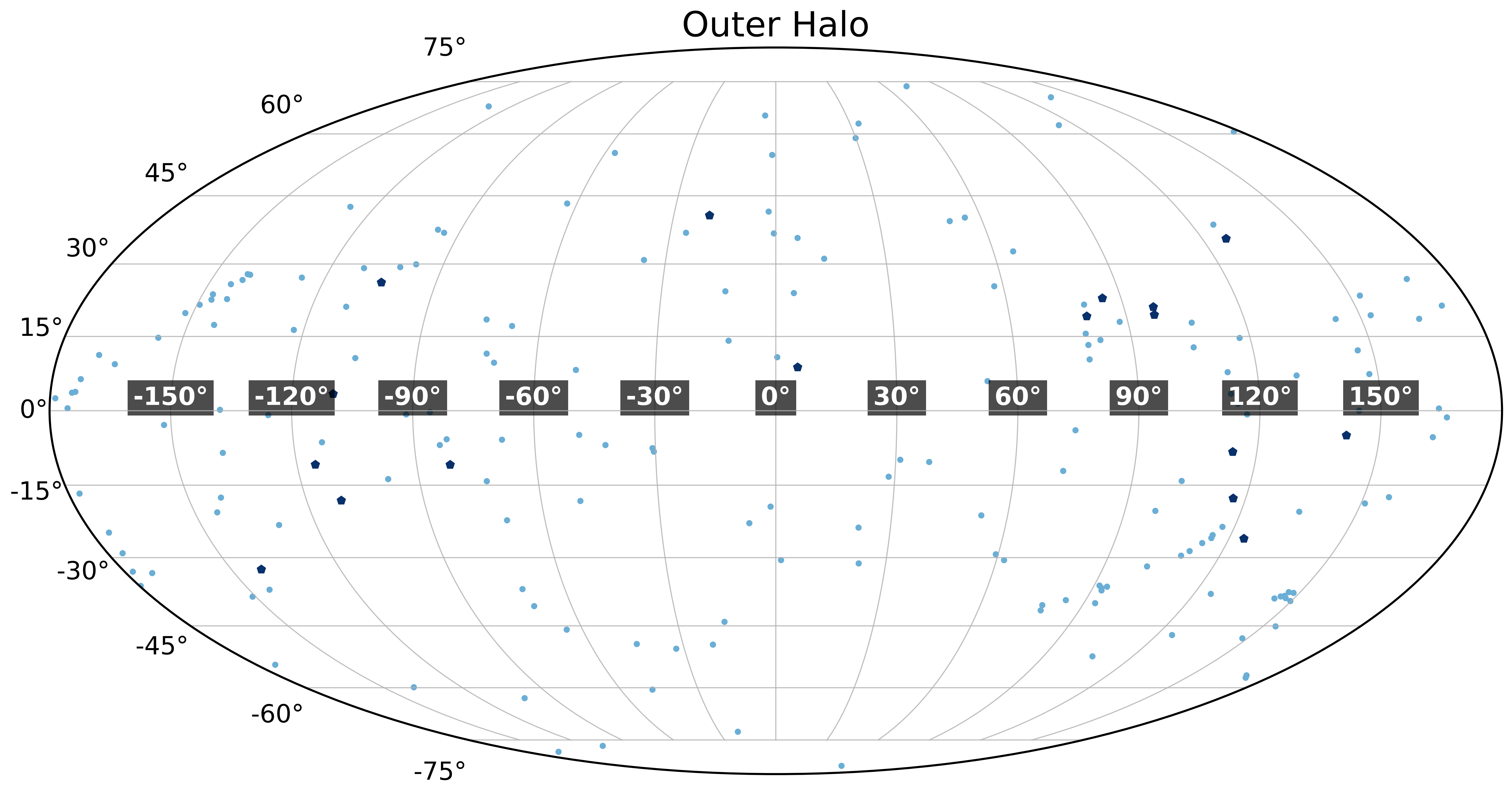}
   
    \caption{
    Present-day spatial distribution of \emph{in situ} r-I and r-II stellar particles in the bulge (top), inner halo (middle), and outer halo (bottom). Small blue points denote r-I stars, while larger dark-blue hexagons denote r-II stars; the latter have been enlarged for visibility. All displayed stellar particles formed within the main Galactic progenitor, although their present-day locations span distinct Galactic components. The presence of \emph{in situ} enriched stars in the halo illustrates how the dynamical evolution of the Galaxy can redistribute stellar populations away from their birth environments while preserving their chemical abundance signatures.
}
    \label{figure:R1R2_galactic_map}
\end{figure}

Figure~\ref{figure:R1R2_galactic_map} shows the present-day spatial distribution of \emph{in situ} r-I and r-II stellar particles within the bulge, inner halo, and outer halo. Although these populations formed within the main Galactic progenitor, some now reside far from the central regions of the Galaxy, including locations associated with the stellar halo. Their chemical abundances reflect the enrichment of their natal gas, whereas their present-day positions reflect the subsequent dynamical evolution of the stellar populations.

This distinction is particularly important for interpreting $r$-process-enhanced halo stars. Although accreted populations dominate the stellar halo, not all enriched halo stars originated in satellite galaxies. As shown in Table~\ref{table:rprocess_inventory}, the \emph{in situ} contribution to the total stellar mass decreases from 25.29\% in the inner halo to only 2.40\% in the outer halo. Nevertheless, the presence of \emph{in situ} r-I and r-II stars in both regions demonstrates that some halo enrichment signatures were inherited within the main Galactic progenitor before those stars reached their present-day locations.

The resulting fossil record therefore encodes two distinct histories: the chemical evolution of the gas from which stars formed and the subsequent dynamical redistribution of those stars during Galactic assembly. Present-day chemical abundances and spatial positions must be interpreted together, but neither uniquely determines the original enrichment environment. We investigate this connection in Section~\ref{section:fossil} by tracing representative stellar particles back to their birth environments.

Taken together, Figures~\ref{figure:cumulative_rprocess}--\ref{figure:R1R2_galactic_map} illustrate how the Galactic $r$-process fossil record emerges from the interplay between chemical enrichment and hierarchical assembly. The integrated stellar Eu inventory is concentrated in the bulge and disk, while the strongest relative enrichment signatures are disproportionately represented among the Eu-bearing populations of the inner halo. The present-day distribution of these signatures reflects both the enrichment histories of their progenitor environments and the subsequent redistribution of stellar populations. We now turn to the Galactic disk, where the spatial distributions of prompt and delayed enrichment products provide a complementary perspective on the transport and mixing of $r$-process material.

\begin{figure}[h!]
\centering
\includegraphics[width=\columnwidth]{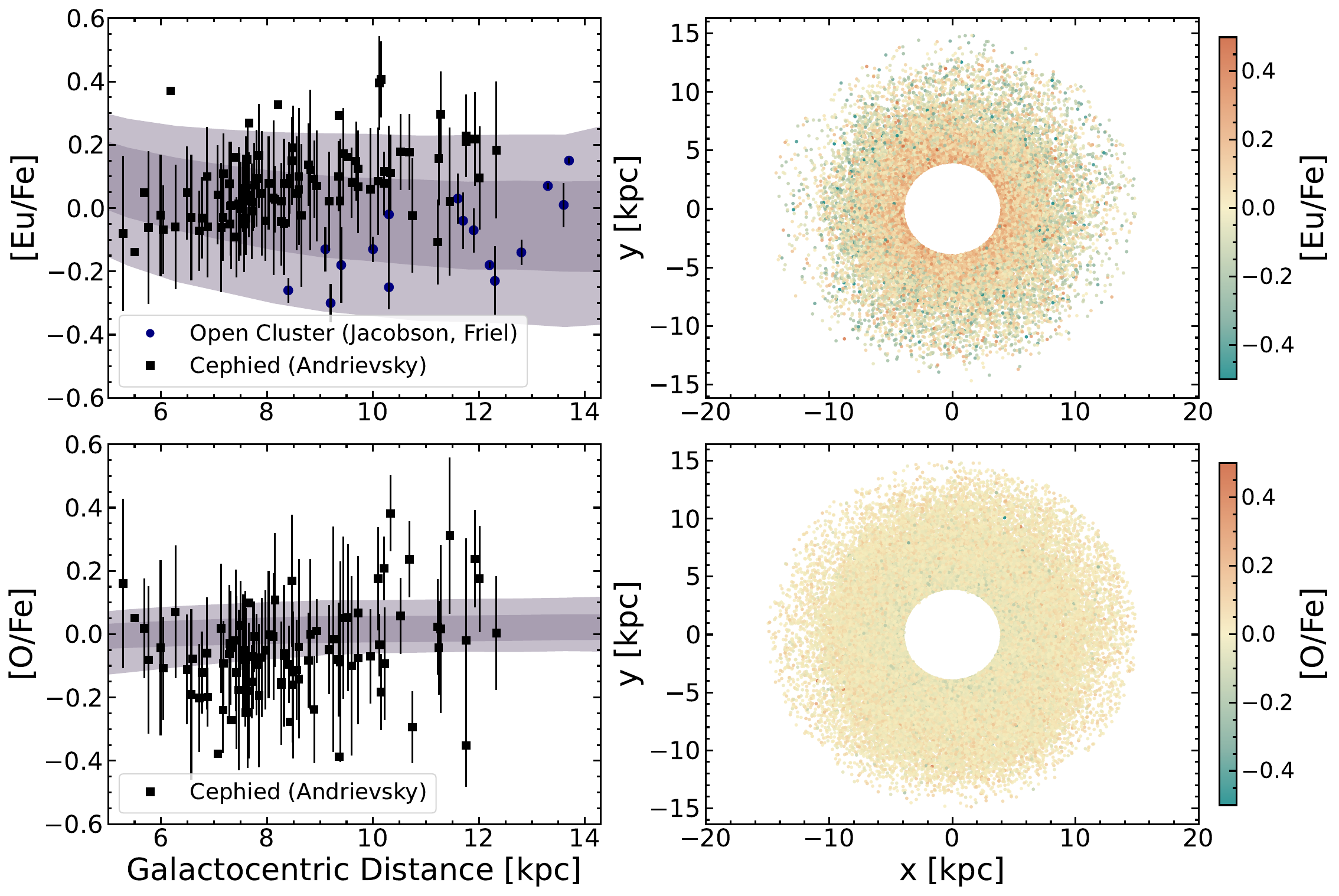}
\caption{
    Present-day radial abundance structure of the simulated Galactic disk for stellar particles younger than 8\,Gyr and with Galactocentric radii between 4 and 15\,kpc. The left panels show the median radial profiles of [Eu/Fe] (top) and [O/Fe] (bottom), normalized to their respective median abundances near the solar circle, together with observational measurements. Black squares represent Cepheid abundances from \citet{AndrievskyI_2002,AndrievskyII_2002,AndrievskyIII_2002}, while blue circles represent open-cluster measurements from \citet{2013_OpenClusters}. The right panels show the spatial distribution of a 5\% subsample of stellar particles, colored by their normalized abundance ratios. O primarily traces prompt enrichment from core-collapse supernovae, whereas Eu traces the delayed contribution from neutron star mergers in the adopted enrichment model. The radial profiles illustrate the large-scale chemical structure of the disk, while the spatial maps reveal localized abundance variations that remain imprinted in stellar populations.
    }
\label{figure:disk_gradient}
\end{figure}

\section{Observable Signatures in the Galactic Disk}
\label{section:disk}

Having established how the products of neutron star mergers are distributed among the principal stellar populations of the simulated Milky Way, we now examine how this enrichment is imprinted on the chemical structure of the Galactic disk.

The disk contains a substantial fraction of the Galaxy's stellar mass and has experienced sustained star formation over much of its history, making it a valuable environment for examining how prompt and delayed nucleosynthetic channels, together with gas transport and mixing, shape Galactic chemical evolution. We first investigate the present-day radial abundance structure and the localized variations superimposed on it, before examining how the large-scale gradients evolved during Galactic assembly.

\subsection{Present-day Radial Abundance Gradients}

To examine the present-day chemical signatures of neutron star merger enrichment, we measure the radial abundance profiles of stellar populations within the simulated Galactic disk. Figure~\ref{figure:disk_gradient} compares the radial behavior of [Eu/Fe] and [O/Fe], normalized to their median values near the solar circle, with available observational measurements \citep{AndrievskyI_2002,AndrievskyII_2002,AndrievskyIII_2002,2013_OpenClusters}.

O and Eu provide complementary tracers of Galactic chemical evolution. O is produced predominantly by massive stars and released promptly through core-collapse supernovae \citep{Sukhbold2016}, whereas Eu is associated with the delayed enrichment from neutron star mergers in the adopted model \citep{Kasen2017}. Their abundance ratios relative to Fe therefore reflect the interplay between distinct nucleosynthetic production timescales \citep{2006ApJ...653.1145K}, the evolving contribution of Type Ia supernovae to the Fe inventory, and the subsequent transport, recycling, and mixing of enriched gas \citep[e.g.,][]{2023Kolborg,Kenoly2026}. The resulting radial abundance structure records the combined effects of nucleosynthesis and the evolving star-forming environment of the Galactic disk.

Figure~\ref{figure:disk_gradient} reveals this chemical structure on two complementary scales. The median radial profiles in the left panels describe the large-scale abundance gradients established through the cumulative history of star formation and enrichment. The spatial maps in the right panels show localized abundance
variations superimposed on these radial trends. Such variations can arise when stars form from gas that has experienced different enrichment and mixing histories \citep[e.g.,][]{2026Zenati}. Once incorporated into stars, these chemical differences can remain preserved even as the surrounding gas continues to evolve.

The O abundance profile provides an important reference for assessing the chemical evolution framework used to interpret Eu. As described in Section~\ref{section:methods}, the simulation adopts mass-dependent nucleosynthetic yields for core-collapse supernovae and fixed yields for Type Ia supernovae. The subgrid mixing prescription was calibrated against the observed dispersion of $\alpha$-element abundances as a function of metallicity \citep{Shen_2015,2018Naiman}. The resulting spatial variations in [O/Fe] reflect the combined effects of stellar enrichment, gas transport, recycling, and mixing, within the limitations of the adopted nucleosynthetic prescriptions.

Within this framework, the simulation reproduces the overall radial behavior of the observed O abundances in the Milky Way. The predicted abundance variations appear somewhat smaller than those indicated by the observational measurements, although the comparison is affected by observational uncertainties and differences in the stellar populations sampled. Agreement with the large-scale O abundance gradient provides a useful consistency check on the modeled chemical evolution of the disk, but does not independently establish the accuracy of the transport and mixing of neutron star merger ejecta. Because Eu is injected after a distribution of merger delays, its enrichment can occur in different gas environments and at different stages of Galactic evolution than the prompt enrichment associated with massive stars.

We next examine how these radial abundance gradients evolved over cosmic time, before returning to the birth environments of $r$-process-enhanced stars in Section~\ref{section:fossil}.

\subsection{Evolution of the Radial Gradients}

The present-day abundance gradients shown in Figure~\ref{figure:disk_gradient} represent the cumulative outcome of billions of years of star formation, chemical enrichment, gas transport, and radial mixing. To investigate how this structure developed, we follow the evolution of the radial abundance gradients of Fe and Eu throughout the assembly history of the simulated Milky Way.

\begin{figure*}[t!]
    \centering
 	\includegraphics[width=0.40\textwidth]{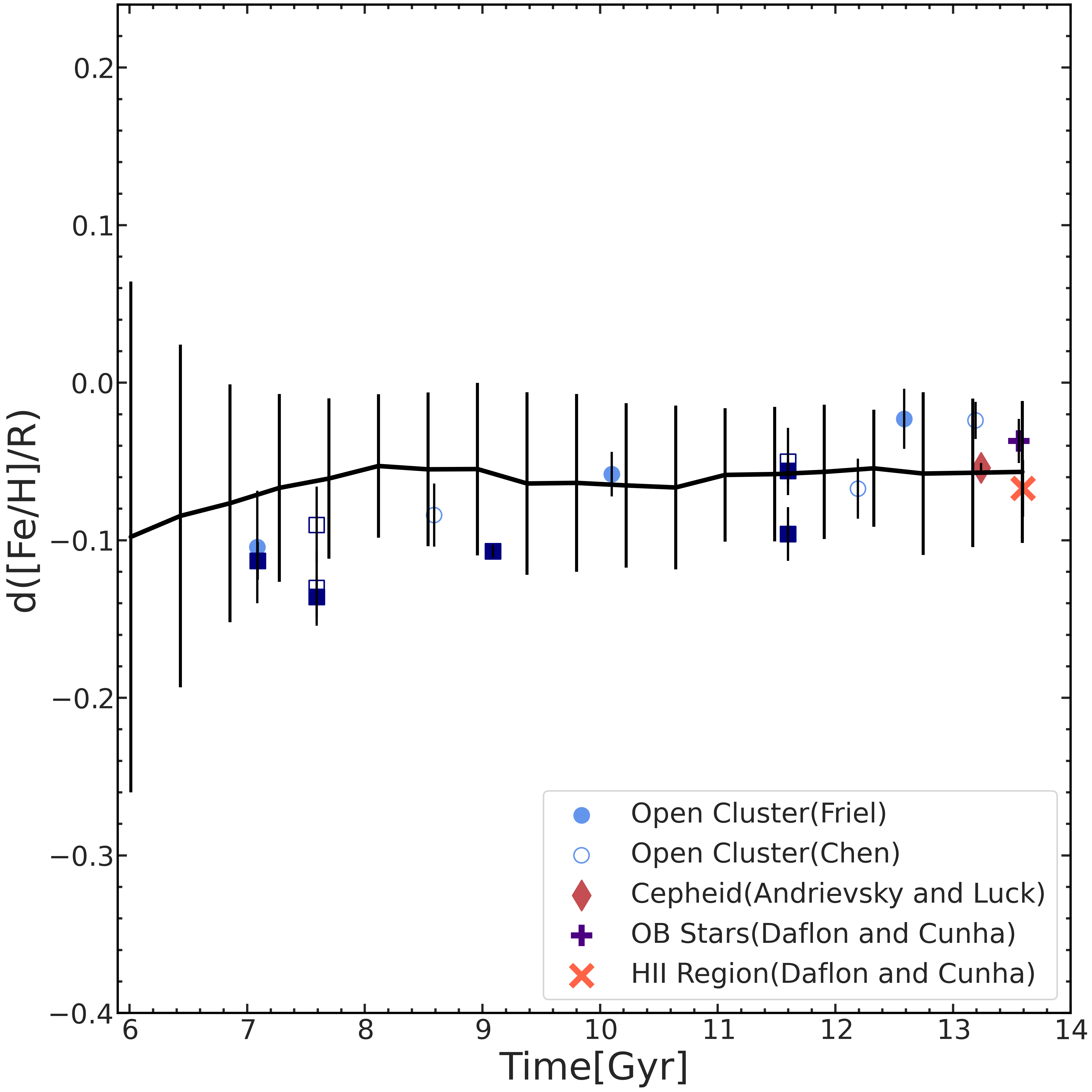}
	\includegraphics[width=0.40\textwidth]{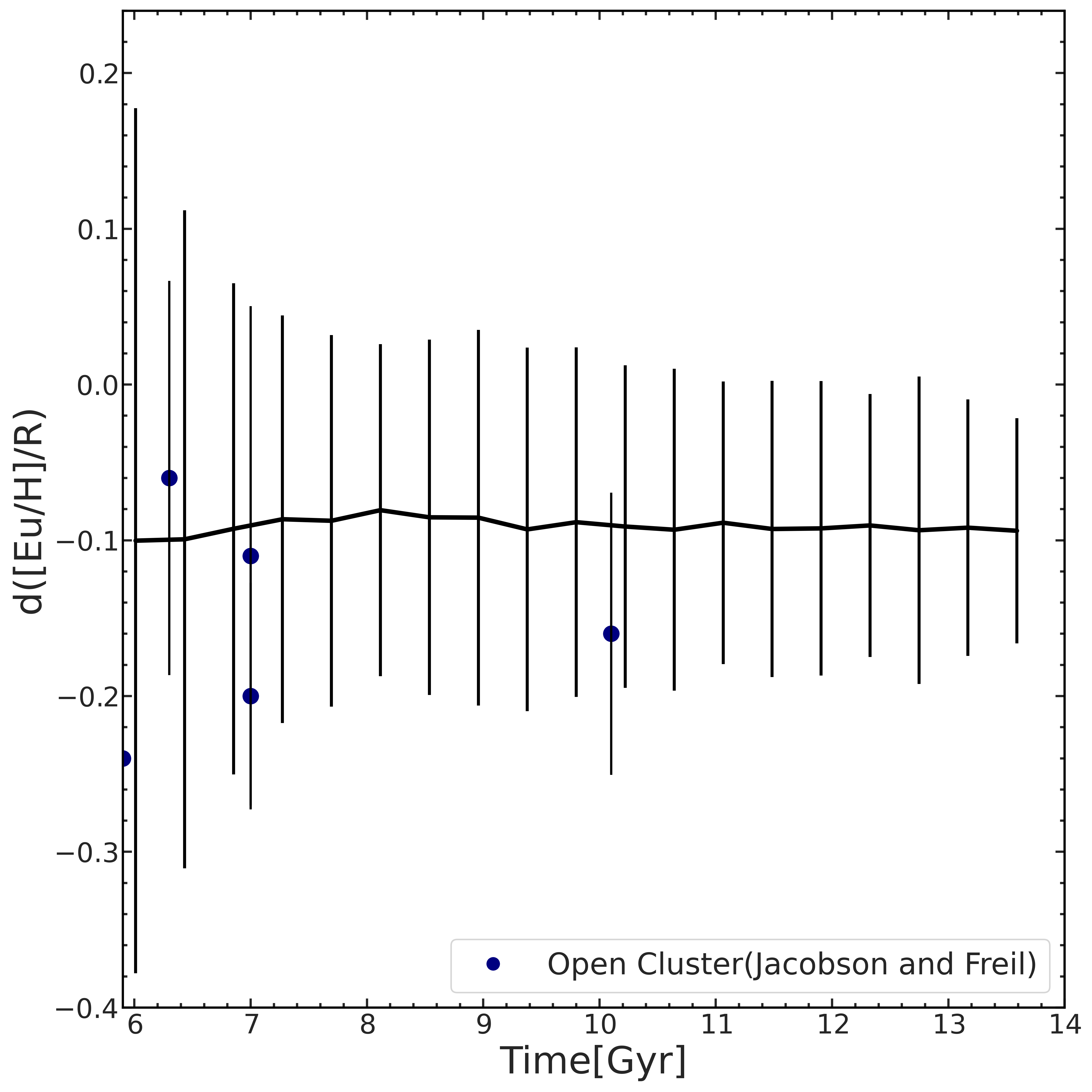}
\caption{
Evolution of the radial abundance gradients of [Fe/H] (left) and [Eu/H] (right) in the simulated Milky Way. The curves show the inferred radial gradients at different epochs, while the error bars indicate their associated uncertainties. Observational estimates of the Fe gradient from planetary nebulae, open clusters, Cepheids, OB stars, and H\,{\sc ii} regions are compiled from \citet{2005_MacielII} and \citet{2006MacielIII}. Available observational constraints on the Eu gradient from open clusters are shown from \citet{2013_OpenClusters}. The simulated Fe gradient exhibits modest evolution broadly consistent with the observational estimates, while the Eu gradient changes comparatively little over the period examined. The latter behavior reflects the combined effects of delayed neutron star merger enrichment and the transport and mixing of enriched gas within the evolving Galactic disk.
}
    \label{figure:time_gradient}
\end{figure*}

The evolution of the Fe abundance gradient reflects the changing contributions of core-collapse and Type Ia supernovae to the Galactic Fe inventory. Massive stars provide prompt enrichment, while Type Ia supernovae progressively contribute Fe as stellar populations evolve. Together with the spatial distribution of star formation and the transport and mixing of enriched gas, these channels shape the temporal evolution of the radial [Fe/H] gradient shown in Figure~\ref{figure:time_gradient}. The simulation reproduces the approximate normalization and modest evolution inferred from planetary nebulae, open clusters, Cepheids, OB stars, and H\,{\sc ii} regions \citep{2005_MacielII,2006MacielIII}, although the observational reconstruction of past metallicity gradients remains uncertain.

The Eu abundance gradient exhibits comparatively little evolution over the period examined. Unlike Fe, which receives contributions from both prompt and delayed channels, Eu is supplied by neutron star mergers in the adopted enrichment model. The spatial distribution of these events reflects the star formation histories of their progenitor populations and the assumed merger delay-time distribution. Subsequent transport, recycling, and mixing of the enriched gas further shape the distribution of Eu available for incorporation into new stars. The weak evolution of the [Eu/H] gradient therefore reflects the combined outcome of delayed enrichment and Galactic gas evolution, rather than requiring a spatially uniform distribution of neutron star merger ejecta.

An important limitation of this interpretation is the assumption of fixed nucleosynthetic yields. In particular, each Type Ia supernova contributes the same Fe yield, independent of progenitor age, metallicity, or explosion channel. The predicted evolution of the Fe gradient is therefore governed by the adopted enrichment rates and delay-time distributions, the spatial history of star formation, and the transport and mixing of ejecta. Systematic variations in Type Ia yields could introduce additional evolution in the Fe gradient. Likewise, variations in the Eu yield among neutron star mergers, which are not represented in the adopted prescription, could affect the predicted Eu distribution.

Despite these simplifications, the correspondence between the simulated and observed Fe gradients suggests that the model captures important aspects of the large-scale chemical evolution of the Galactic disk. Observational constraints on the temporal evolution of the Eu gradient remain considerably more limited, making an equally stringent comparison difficult at present. The predicted weak evolution of [Eu/H] therefore provides a testable outcome of the adopted neutron star merger enrichment and gas transport framework, which can be confronted with future abundance measurements spanning a broader range of stellar ages and Galactocentric radii.

The radial gradients describe the large-scale evolution of the disk, but they do not capture the full chemical information revealed by the localized abundance variations in Figure~\ref{figure:disk_gradient}. These variations preserve differences in the enrichment and mixing histories of the gas from which stars formed. In the following section, we move from the global evolution of the disk to this local fossil record by tracing selected stars back to their birth environments.

\section{The Origin of the $r$-process Stellar Fossil Record}
\label{section:fossil}

The abundance gradients examined in the previous section describe the large-scale chemical evolution of the Galactic disk. Superimposed on these gradients are localized abundance variations that reflect differences in the enrichment and mixing histories of star-forming gas. For a relatively rare and delayed source such as neutron star mergers, these variations provide an important complement to the mean Galactic abundance trends, potentially preserving signatures of enrichment that would otherwise be obscured by subsequent mixing.

Stars inherit the chemical composition of their birth material, but their present-day locations need not correspond to the environments in which they formed. Hierarchical assembly, satellite accretion, and the subsequent dynamical evolution of the Galaxy redistribute stellar populations while preserving much of the chemical information established at birth. To investigate the origin of the present-day $r$-process fossil record, we first examine how stellar age and Eu enhancement are related across different Galactic components and formation histories. We then trace selected present-day halo stars back to their birth environments to explore how their chemical signatures were established and subsequently redistributed.

\subsection{Birth Epochs of $r$-Process-Enhanced Stars}

\begin{figure}[h!]
    \centering
    \includegraphics[width=0.50\textwidth]{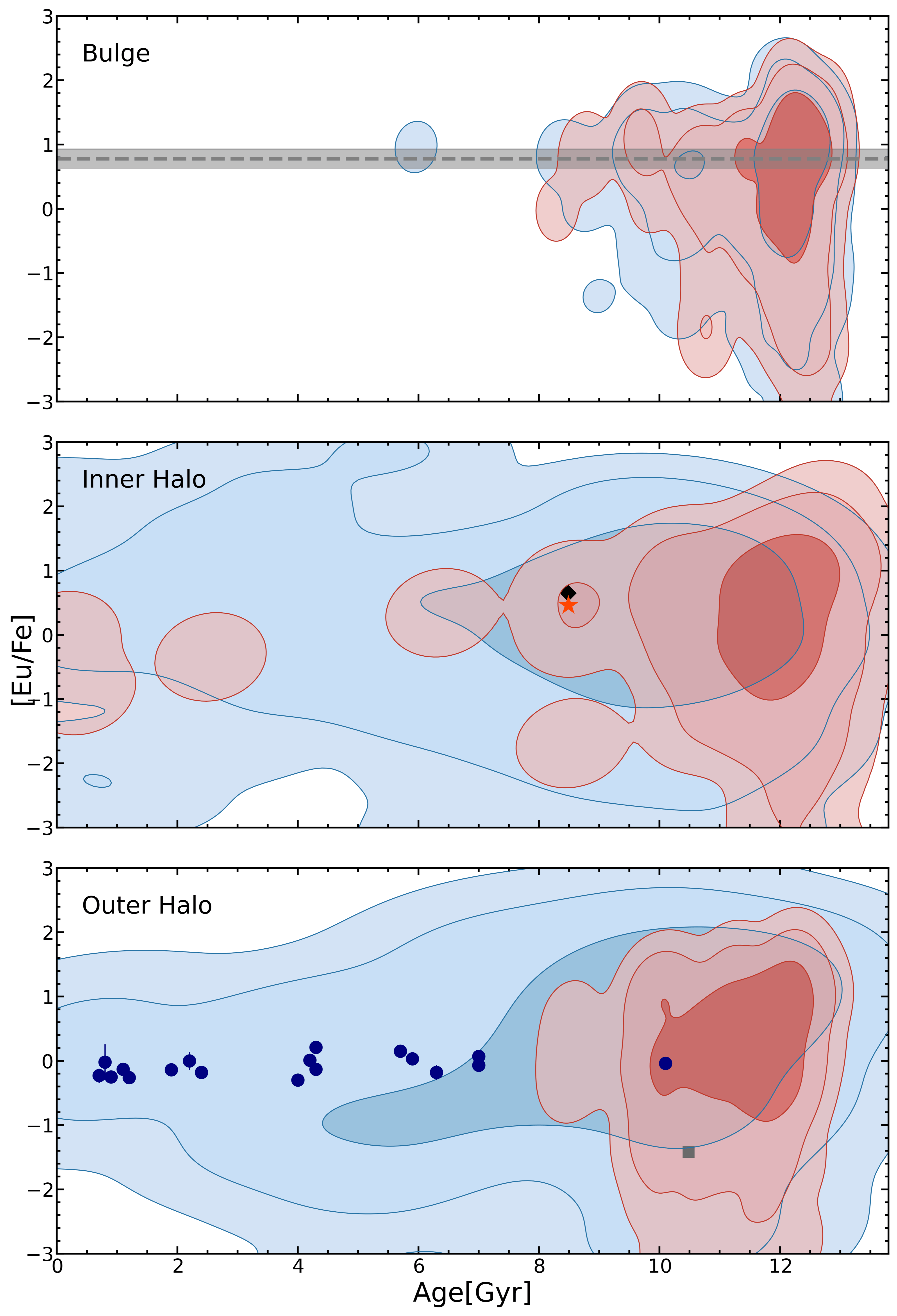}
 
    \caption{
Joint distribution of stellar age and [Eu/Fe] for metal-poor stars (${\rm [Fe/H]}<-2$) in the bulge (top), inner halo (middle), and outer halo (bottom). Blue and red contours represent populations formed \emph{in situ} within the main Galactic progenitor and \emph{ex situ} in subsequently accreted systems, respectively. The contours illustrate the distribution of ages and Eu enhancements within each population. Selected \emph{in situ} stellar particles are identified by diamond and star symbols in the inner halo and by a square in the outer halo. The same symbols identify their reconstructed birth environments in Figure~\ref{figure:in-situ_born}. Observational measurements and errors from \citet{2013_OpenClusters} (blue circles and error bars) and \citet{2019_Forsberg,2023_Forsberg} (gray dashed line and gray contours for error) are included for comparison.
}
    \label{figure:age_contour}
\end{figure}

Figure~\ref{figure:age_contour} shows the joint distribution of stellar age and [Eu/Fe] for metal-poor stars with ${\rm [Fe/H]}<-2$ in the bulge, inner halo, and outer halo. The populations are separated according to whether they formed \emph{in situ} within the main Galactic progenitor or \emph{ex situ} in systems that were subsequently accreted.

The distributions reveal that stellar age alone does not uniquely determine the level of $r$-process enrichment. Stars of comparable age can exhibit a substantial range of [Eu/Fe], reflecting differences in the chemical histories of their natal gas. In particular, the delayed and discrete nature of neutron star merger enrichment means that the Eu abundance inherited by a star depends on whether merger ejecta were deposited, retained, and mixed into its star-forming environment before its formation. The resulting [Eu/Fe] also depends on the accompanying Fe enrichment. Consequently, stars formed at similar epochs can preserve distinct chemical signatures, even within the same Galactic component.

This distinction is particularly important for the stellar halo. As discussed in Section~\ref{section:inventory}, the contribution of \emph{ex situ} stellar populations increases substantially from the inner to the outer halo. These stars originated in progenitor systems with potentially different star formation, enrichment, and mixing histories before their incorporation into the Milky Way. Consequently, stars with similar ages and metallicities need not exhibit similar [Eu/Fe], since the gas from which they formed may have experienced different histories of neutron star merger enrichment. The diversity of Eu abundances therefore provides information about the chemical evolution of the progenitor populations that contributed to the present-day halo.

At the same time, not every present-day halo star originated in an accreted satellite. The highlighted stellar particles in Figure~\ref{figure:age_contour} belong to the smaller \emph{in situ} populations identified in the inner and outer halo. Although these stars formed within the main Galactic progenitor, they now reside in the stellar halo. Their histories provide an opportunity to distinguish the chemical conditions established at birth from the subsequent dynamical evolution that determined their present-day locations. We examine their birth environments directly in the following subsection.

\subsection{Reconstructing Stellar Birth Environments}

\begin{figure}[h!]
    \centering
    \includegraphics[width=0.50\textwidth]{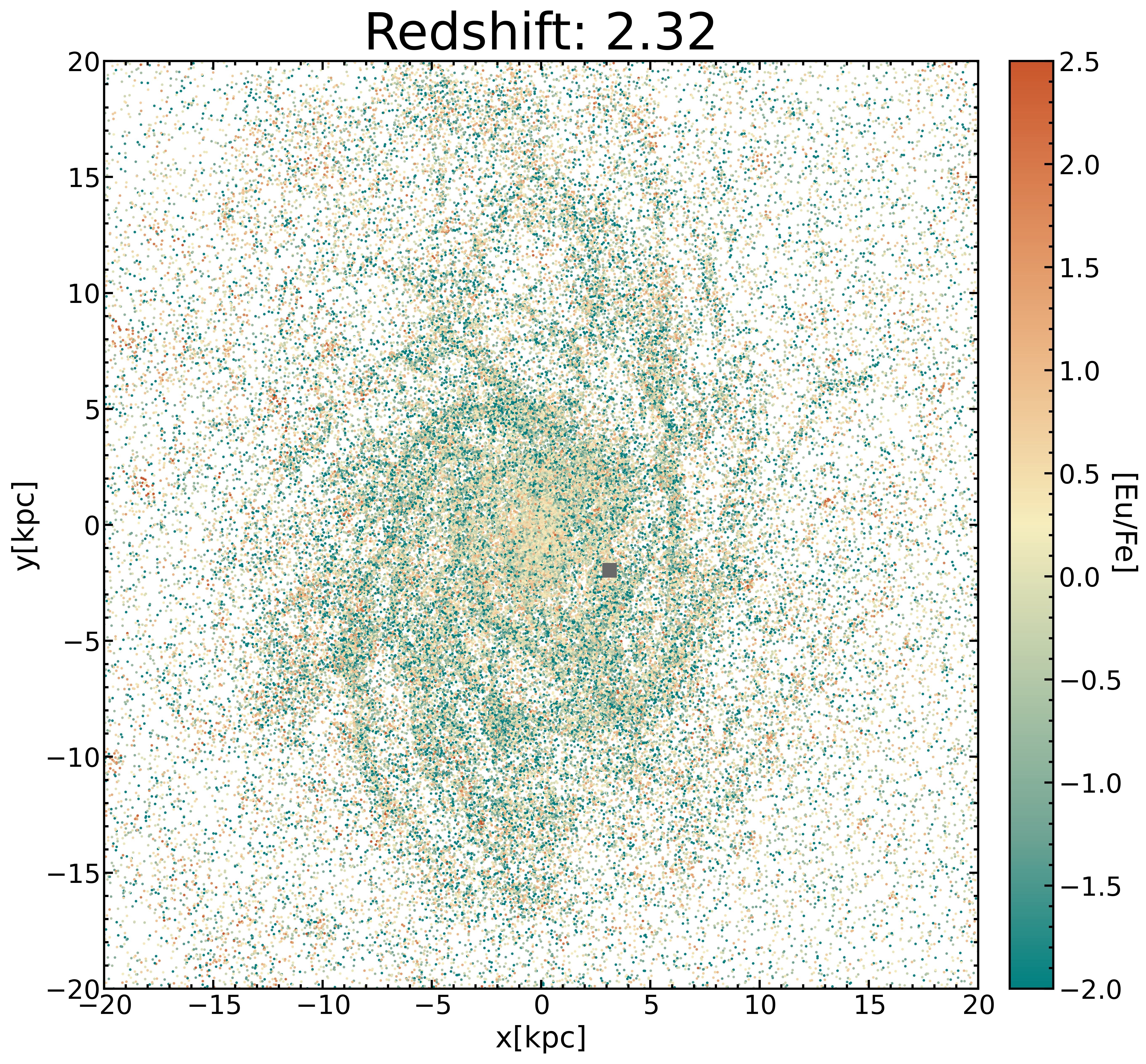}
    \includegraphics[width=0.50\textwidth]{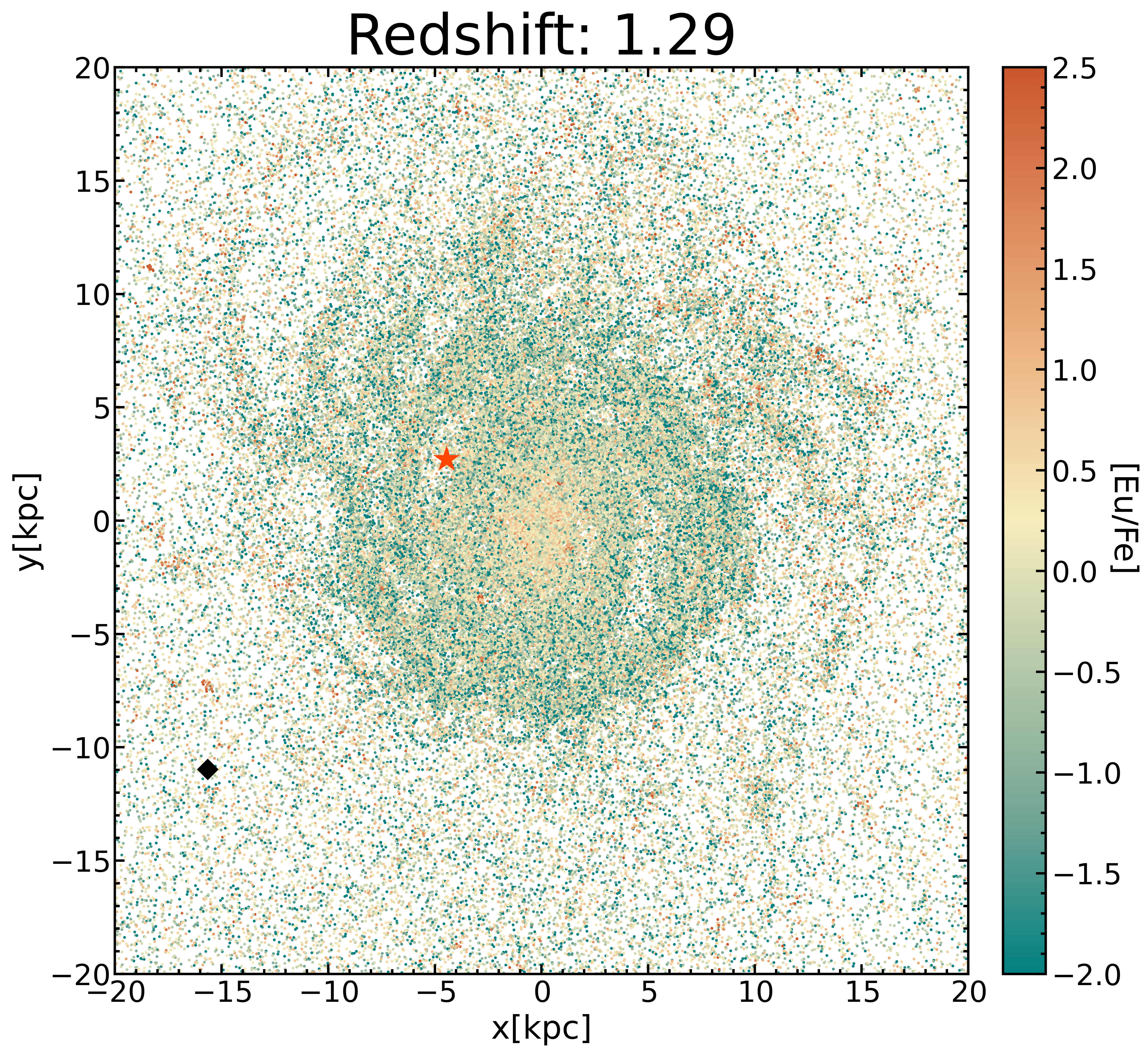}
    \caption{
Reconstructed birth environments of the three \emph{in situ} stellar particles highlighted in Figure~\ref{figure:age_contour}. The maps show the gas distribution within the main Galactic progenitor at the formation epochs of the selected stars, colored by [Eu/Fe]. The square identifies the particle currently residing in the outer halo, while the diamond and star identify the two particles currently residing in the inner halo. Matching symbols in Figures~\ref{figure:age_contour} and \ref{figure:in-situ_born} connect each star's present-day properties to its natal environment. Although all three stars reside in the stellar halo at $z=0$, they formed within the main Galactic progenitor. The maps illustrate the spatial variation of Eu enrichment in their birth environments and the distinction between stellar formation origin and present-day Galactic location.
}
    \label{figure:in-situ_born}
\end{figure}

To investigate the origin of the abundance patterns preserved by individual stars, we trace the three highlighted stellar particles in Figure~\ref{figure:age_contour} backward through the simulation to their formation epochs. Figure~\ref{figure:in-situ_born} shows the gas-phase [Eu/Fe] distribution surrounding each particle at birth. The symbols are preserved between the two figures, allowing the present-day chemical properties of these halo stars to be connected directly to their natal environments.

The reconstructed histories demonstrate that present-day Galactic location does not uniquely identify formation environment. All three stars reside in the halo at $z=0$, yet they formed within the main Galactic progenitor and subsequently reached larger Galactocentric distances. These examples complement the population-level results of Section~\ref{section:inventory}. Although the stellar halo is increasingly dominated by \emph{ex situ} populations at larger radii, it also contains stars that formed \emph{in situ} and were subsequently redistributed during Galactic evolution.

The birth environments provide an additional perspective on the chemical structure of the star-forming gas. The two stellar particles that presently reside in the inner halo formed at different locations within the main progenitor yet inherited similar [Eu/Fe] ratios. Their comparable abundance ratios illustrate how spatially separated star-forming regions can produce similar chemical signatures, even when their enrichment histories differ. Transport and mixing of merger-produced material may contribute to this correspondence, although similar [Eu/Fe] ratios alone cannot establish whether the regions shared a common enrichment source or experienced comparable enrichment and mixing histories.

At the same time, the gas distributions in Figure~\ref{figure:in-situ_born} exhibit spatial variations in [Eu/Fe], indicating that the star-forming material was not chemically uniform.
These variations are consistent with the combined effects of localized enrichment and incomplete mixing of nucleosynthetic ejecta. The abundance inherited by an individual star therefore depends on the chemical state of its natal gas at the time of formation, rather than solely on its position within the larger Galactic structure.

This connection provides a physical interpretation of the coexistence of large-scale radial gradients and localized abundance variations discussed in Section~\ref{section:disk}. Gas transport and mixing can redistribute enriched material and reduce chemical differences between star-forming regions, while stars that formed before this process is complete retain the abundance signatures of their birth environments. Subsequent evolution of the gaseous reservoir does not erase the chemical information already incorporated into those stellar populations.

The present-day stellar $r$-process fossil record therefore reflects the combined effects of nucleosynthesis, chemical transport, star formation, and Galactic dynamics. Large-scale abundance
patterns record the cumulative enrichment history of the Galaxy, while individual stars preserve chemical differences established in their natal environments. Hierarchical assembly and subsequent dynamical evolution redistribute these stellar populations, separating their present-day locations from the environments in which their abundance signatures originated. To determine how much of the synthesized $r$-process material ultimately becomes incorporated into stellar fossils, we next examine its evolution within the Galactic gaseous reservoir.

\section{The Gaseous Reservoir of $r$-Process Material}
\label{section:gas}

The previous section demonstrated that stars preserve the chemical conditions of their natal gas clouds, providing a fossil record of localized neutron star merger enrichment. Equally important, however, is the evolution of the gaseous reservoir itself, which regulates how efficiently newly synthesized elements are retained within the Galaxy, transported through the interstellar and circumgalactic media, and ultimately incorporated into subsequent generations of stars.

The efficiency with which newly synthesized elements are incorporated into stars depends not only on their production yields, but also on where and when their sources inject material into the Galaxy. Core-collapse supernovae closely follow ongoing star formation and therefore deposit their ejecta predominantly within the dense star-forming regions of the Galactic disk. Type Ia supernovae enrich the Galaxy on longer timescales and consequently trace a more spatially extended stellar population. Neutron star mergers are also delayed relative to star formation and, in the enrichment prescription adopted here, approximately trace the evolving stellar distribution \citep{Shen_2015}. Their $r$-process ejecta are therefore deposited over a more extended spatial distribution than the products of core-collapse supernovae. Material injected at larger Galactocentric distances is less tightly coupled to the dense star-forming reservoir and can be more readily transported into the outer halo and circumgalactic medium by galactic winds.

\begin{figure*}[th!]
	\centering
     \includegraphics[width=0.4\textwidth]{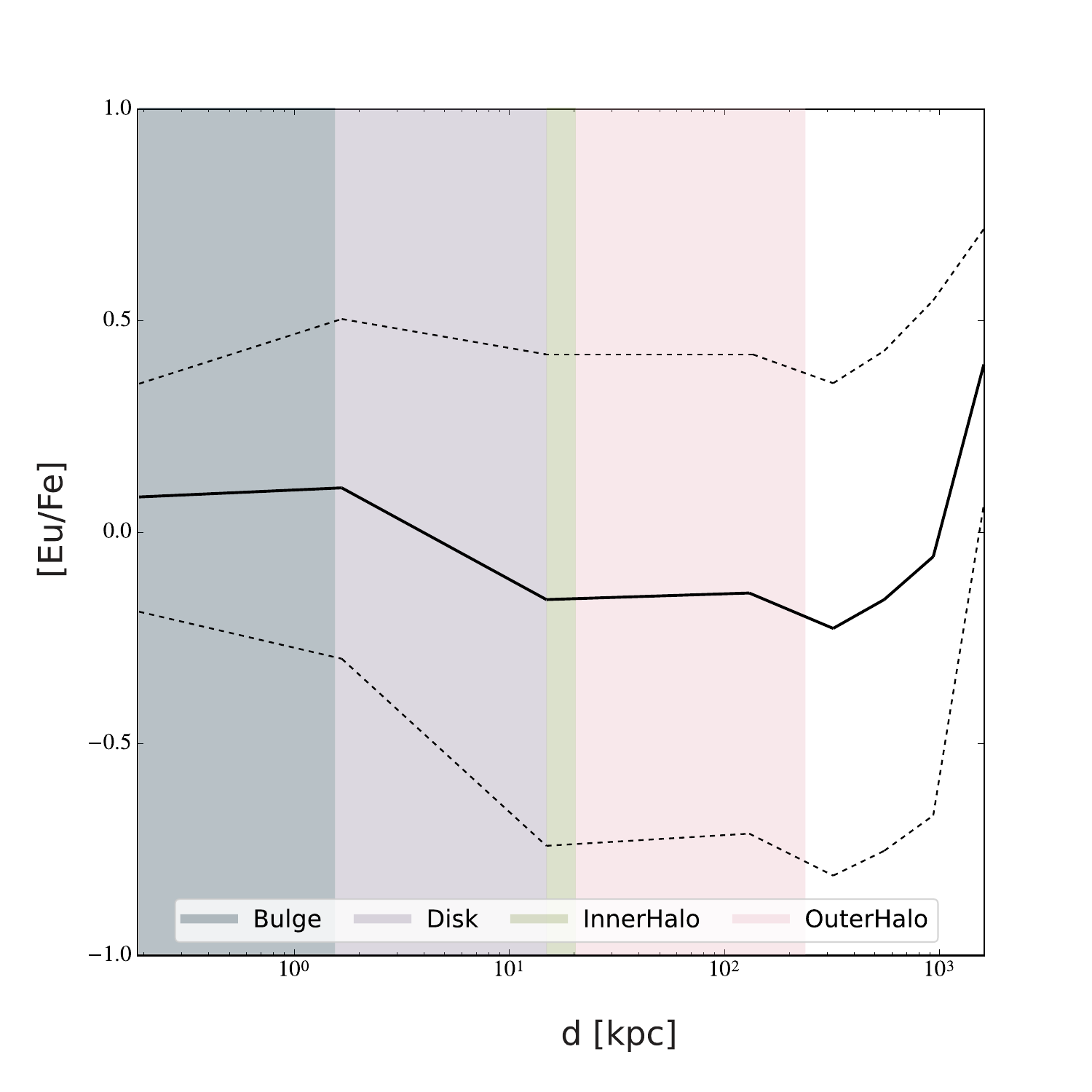}
     \includegraphics[width=0.4\textwidth]{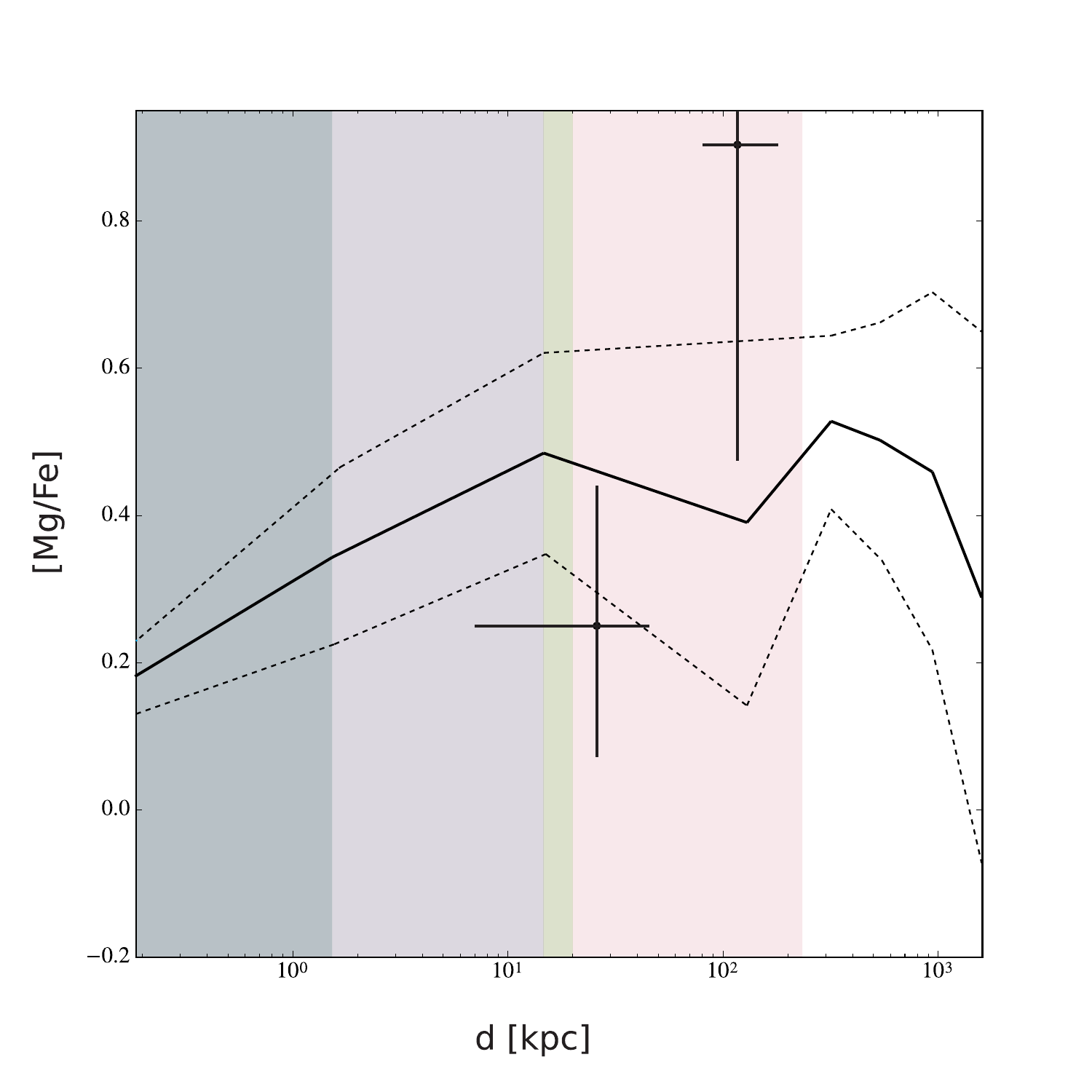} 	
        \caption{
Gas-phase abundance structure of the Milky Way at $z=3.4$, near the peak  of the star formation history in the {\tt Eris} simulation. The radial distributions of [Eu/Fe] restricted to be between -2 to 1 (left) and [Mg/Fe] (right) are shown from the Galactic bulge through the disk, inner halo, outer halo, and into the circumgalactic medium. The central curves show the characteristic abundance at each radius, while the surrounding distributions illustrate the dispersion of the gas. Magnesium traces prompt enrichment from core-collapse supernovae, Eu traces delayed enrichment from neutron star mergers, and Fe receives an important delayed contribution from Type Ia supernovae. [Mg/Fe] peaks near the star-forming disk and declines toward larger radii, whereas [Eu/Fe] remains comparatively flat before increasing in the outer halo and circumgalactic medium. The latter behavior demonstrates the preferential transport of $r$-process material into the outskirts of the Galaxy. Median [Mg/Fe] measurements for two star-forming galaxies from \citet{Zahedy_2017} are shown for comparison.
}
     \label{figure:gas_radial_gradient}
\end{figure*}

To examine these differences directly, we consider the gaseous component at $z=3.4$, near the peak of the star formation history in {\tt Eris}. Figure~\ref{figure:gas_radial_gradient} compares the radial distributions of gas-phase [Eu/Fe] and [Mg/Fe]. Magnesium provides a tracer of prompt core-collapse supernova enrichment, Eu traces neutron star mergers, and Fe receives contributions from both core-collapse and delayed Type Ia supernovae. Since {\tt Eris} does not track magnesium, we use [O/Fe] as a proxy for [Mg/Fe]. The two abundance ratios therefore provide a direct comparison of how the spatial distributions and characteristic timescales of the three enrichment channels are imprinted on the gaseous reservoir.

The [Mg/Fe] profile rises through the inner Galaxy, reaches a maximum near the star-forming disk, and then declines toward larger Galactocentric distances. This behavior reflects the concentration of core-collapse supernovae within regions of active star formation: magnesium enrichment closely follows the star-forming disk, whereas the delayed Type Ia contribution to Fe is distributed over a more extended stellar population. The decline of [Mg/Fe] outside the disk therefore reflects the changing relative contributions of prompt magnesium enrichment and the more spatially extended Fe enrichment, together with the differential transport of their ejecta by galactic winds.

The behavior of [Eu/Fe] is qualitatively different. The ratio remains comparatively flat across much of the Galaxy before increasing in the outer halo and circumgalactic medium. Unlike magnesium, europium is injected by a delayed source that, in the adopted enrichment model, follows a more extended stellar distribution. Consequently, neutron star merger ejecta can enrich gas at larger Galactocentric distances, including regions less directly connected to ongoing star formation. The rising [Eu/Fe] at large radii indicates an increasing relative abundance of
europium compared with iron, consistent with the combined effects of spatially extended merger enrichment and subsequent gas transport. This behavior illustrates how the location and timing of enrichment can shape the chemical composition of the circumgalactic reservoir.

The contrasting behavior of [Mg/Fe] and [Eu/Fe] demonstrates that the Galactic abundance inventory cannot be understood solely in terms of nucleosynthetic production. Where an enrichment event occurs determines how efficiently its ejecta are retained within the star-forming reservoir. Elements injected predominantly within the disk are more readily recycled into subsequent generations of stars, whereas material deposited at larger radii has a greater probability of remaining in the gaseous halo or being transported into the circumgalactic medium. Neutron star mergers therefore produce not only a stellar fossil record but also an extended gaseous $r$-process reservoir.

This distinction can be quantified by comparing the present-day stellar inventory with the cumulative production of $r$-process material by neutron star mergers. We find that approximately 32\% of the synthesized $r$-process material is represented in the stellar inventory at $z=0$, excluding the transition region. This fraction is obtained by dividing the total Eu mass in these stellar components, $5.65\,M_\odot$, by the cumulative Eu mass injected into the simulation following \citet{Shen_2015}. Adopting an $r$-process ejecta mass of $0.05\,M_\odot$ per merger and $3.76\times10^5$ neutron star mergers gives a total injected $r$-process mass of $1.88\times10^4\,M_\odot$. Using the adopted solar $r$-process
abundance ratio, $M_{\rm Eu}/M_{\rm rp}=9.3\times10^{-4}$, this corresponds to $17.48\,M_\odot$ of synthesized Eu.

The stellar fossil record therefore preserves only a fraction of the cumulative enrichment produced by neutron star mergers. An important reason is that the spatial distribution of $r$-process enrichment differs from that of elements produced promptly by massive stars. Whereas oxygen and other $\alpha$-elements are injected predominantly into the star-forming regions of the Galaxy, the delayed nature of neutron star mergers allows a larger fraction of their ejecta to be deposited at greater Galactocentric distances. Material injected into these
lower-density environments is less likely to participate directly in subsequent star formation and can be more readily transported outward by galactic winds.

The extended Eu distribution relative to prompt $\alpha$-element enrichment in Figure~\ref{figure:gas_radial_gradient} is consistent with this picture. It suggests that the Galactic environment in which $r$-process material is deposited plays an important role in determining how much of it is ultimately preserved in stars. The remaining material may reside in the interstellar or circumgalactic gas \citep{2025ApJ...982..144N}, or be transported farther outward through galactic outflows. The stellar $r$-process inventory therefore reflects not only the integrated production of neutron star mergers, but also the differential retention and recycling of their ejecta relative to elements synthesized by more spatially concentrated sources.

\section{From Galactic $r$-Process Enrichment to Rocky-Planet Habitability} \label{section:planets}

The Galactic distribution of $r$-process material may have consequences beyond stellar abundances. Long-lived radioactive isotopes such as $^{232}$Th, $^{235}$U, and $^{238}$U contribute to the internal heat budget of rocky planets over Gyr timescales and can therefore influence their thermal and magnetic evolution \citep{Nimmo2020,2025ApJ...991L..39C}. In Earth-like planets, increased radiogenic heating of the mantle can reduce heat extraction from the core and, for sufficiently large radioactive inventories, temporarily suppress the convective dynamo \citep{Nimmo2020}. Dynamo persistence is not itself a measure of habitability, but provides one physically motivated connection between Galactic chemical evolution and the long-term evolution of rocky planets.

Although planetary thermal evolution depends on accretion, differentiation, impacts, and subsequent geological processes, an important initial condition is the abundance of radiogenic material relative to the elements from which a rocky planet forms. Following \citet{2025ApJ...991L..39C}, the relevant quantity is therefore not simply the absolute abundance of $r$-process material, but its abundance relative to the bulk planetary inventory. For an Earth-like composition, a useful conceptual measure is

\begin{equation}
\frac{M_{\rm radiogenic}}{M_{\rm bulk\,Earth}}
\approx
\frac{M_{\rm U+Th}}{M_{\rm Fe+O+Si+Mg}},
\end{equation}

where U and Th represent the long-lived $r$-process radionuclides considered here, and Fe, O, Si, and Mg account for most of Earth's bulk composition. This expression illustrates the physical quantity of interest, rather than an abundance ratio that can be measured directly in stars.

Direct measurements of U and Th are difficult, however, and Eu provides a useful observational tracer of heavy $r$-process enrichment \citep{Botelho2019}. Identifying an appropriate denominator introduces an additional complication. The major elements contributing to the bulk composition of rocky planets have different nucleosynthetic origins, and their relative abundances need not remain constant throughout Galactic evolution. Previous studies have therefore used [Eu/$\alpha$] to characterize the $r$-process inventory relative to $\alpha$-element enrichment \citep[e.g.,][]{Nimmo2020}. This ratio is useful but does not directly measure the radiogenic mass fraction of a rocky planet: iron is not an $\alpha$ element, and oxygen, although a major constituent of Earth, is not itself a refractory element.

These distinctions are relevant to the present calculation. Although the simulation does not provide the complete elemental inventory needed to reconstruct the bulk composition of rocky planets, it allows us to examine the relative enrichment of Eu and O. We therefore adopt [Eu/O] as a proxy for the abundance of heavy $r$-process material relative to prompt $\alpha$-element enrichment, while using [Fe/H] to select stellar populations with metallicities relevant to rocky-planet formation. This approach provides a connection between Galactic chemical evolution and potential planetary radioactive inventories, without assuming that [Eu/O] directly determines planetary composition.

Building on the thermal-evolution calculations of \citet{Nimmo2020}, \citet{2025ApJ...991L..39C} identified [Eu/$\alpha$] $\simeq 0.06$ as an enrichment level associated with a dynamo interruption of approximately 40 Myr in their fiducial Earth-mass model. They also found that [Eu/$\alpha$] varies systematically with metallicity, suggesting that Galactic chemical evolution can produce substantial differences in the radioactive inventories inherited by rocky planets. We use this benchmark as an illustrative reference for interpreting our [Eu/O] distribution, recognizing that the two abundance ratios are not strictly equivalent.

\begin{figure*}[t!]
    \centering
    \includegraphics[width=0.5\textwidth]
    {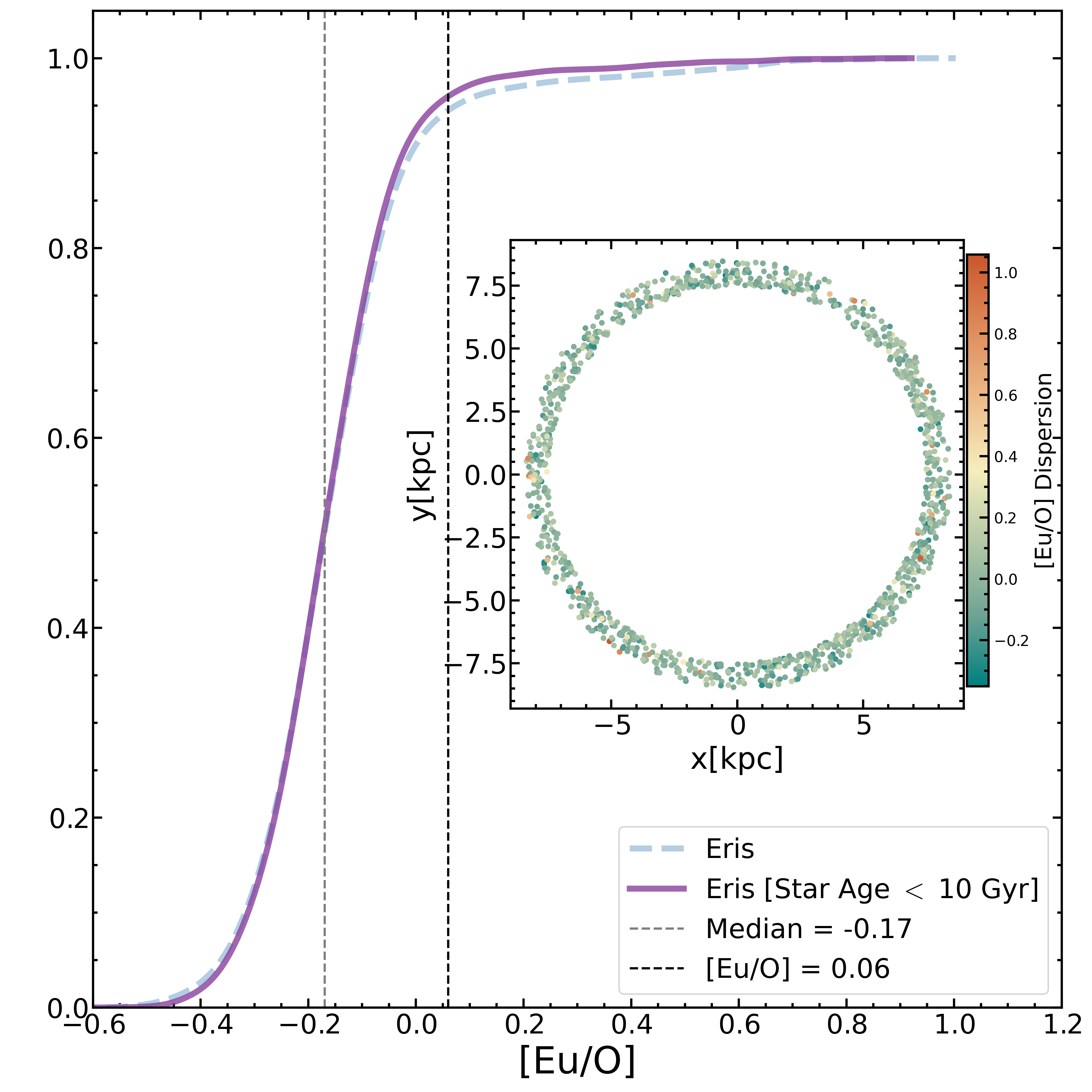}
    \caption{
    Cumulative distribution of [Eu/O] for 1,199 stellar particles near the solar circle, at $r=8\pm0.5$\,kpc, with $-0.5<[{\rm Fe/H}]<0.5$. The purple curve additionally restricts the sample to stellar ages below 10 Gyr. The grey dashed line marks the median [Eu/O] of $-0.17$ dex, while the black dashed line at [Eu/O] $=0.06$ marks the illustrative high-radiogenic-inventory benchmark motivated by \citet{2025ApJ...991L..39C} and the planetary thermal-evolution calculations of \citet{Nimmo2020}. The inset shows the spatial distribution of the selected stellar particles near the solar circle, colored by their deviation in [Eu/O] from the sample median. The standard deviation of [Eu/O] is 0.15 dex.
    }
    \label{figure:sun-like_phase_plot}
\end{figure*}

Our calculation provides a cosmological context for this connection by following the production of $r$-process material by neutron star mergers, its transport and mixing through the Galaxy, and its eventual incorporation into stars. Figure~\ref{figure:sun-like_phase_plot} shows the resulting [Eu/O] distribution for 1,199 stellar particles near the solar circle, at $r=8\pm0.5$\,kpc, with $-0.5<[{\rm Fe/H}]<0.5$. These particles represent a near-solar-metallicity population relevant to the formation of Sun-like planetary systems.

The simulated population exhibits a distribution of relative $r$-process enrichment, with a median [Eu/O] of $-0.17$ dex and a standard deviation of $0.15$ dex. Only 5.5\% of the selected stellar particles have ${\rm [Eu/O]}>0.06$, while 94.5\% lie below this illustrative high-radiogenic-inventory benchmark. As in \citet{2025ApJ...991L..39C}, we also find that most of the population below this threshold has relatively high oxygen abundances: 93.1\% of particles with ${\rm [Eu/O]}<0.06$ have ${\rm [O/H]}>-0.25$.

These differences arise naturally from the distinct enrichment histories of the elements incorporated into planet-forming material. Oxygen is produced predominantly by massive stars, whereas heavy $r$-process elements are supplied by rarer, delayed neutron star mergers. The relative abundances inherited by stellar populations therefore depend on the timing and location
of enrichment, as well as the subsequent transport and mixing of the ejecta. The distribution of [Eu/O] near the solar circle thus provides another manifestation of the Galactic fossil record, expressed in the chemical composition of potential planet-forming environments.

If the relative abundances of heavy $r$-process elements are inherited by planetary systems, these differences may translate into variations in their initial inventories of long-lived radionuclides. Their subsequent geophysical consequences will depend on planet mass, composition, differentiation, mantle rheology, and initial thermal conditions \citep{Nimmo2020,2025ApJ...991L..39C}.The abundance distribution therefore does not establish a sharp criterion for habitability or predict dynamo activity for individual planets.
Rather, it identifies a Galactic contribution to the diversity of planetary thermal histories: even planets with similar sizes, orbits, and irradiation environments may inherit different radiogenic inventories. This provides an additional dimension for comparing rocky planets with Earth, linking their potential geophysical evolution to the nucleosynthetic history of the Milky Way.

\section{Conclusion and Summary}
\label{sec:summary}

The abundance of $r$-process elements in present-day stars is not simply a record of where these nuclei were synthesized. It reflects the combined effects of nucleosynthetic production, transport, mixing, and hierarchical assembly over the history of the Galaxy. In this work, we have used the cosmological Milky Way analogue {\tt Eris} to follow this fossil record from neutron star merger enrichment through the gaseous reservoir and into the stellar populations that survive at $z=0$. Our results reveal an important distinction between where most of the Galactic stellar $r$-process inventory resides and where the strongest relative enrichment signatures are preserved. Our main findings can be summarized as follows:

\begin{itemize}

\item The majority of the stellar $r$-process inventory resides in the bulge and disk, while the strongest relative enrichment signatures are more prevalent in the halo. The bulge and disk together contain $99.56\%$ of the stellar Eu inventory, reflecting their dominant contribution to the Galactic stellar population. In contrast, the fraction of Eu-bearing stellar mass classified as strongly $r$-process-enhanced (r-II) reaches $0.46\%$ in the inner halo, compared with $0.18\%$ in the bulge, $0.05\%$ in the disk, and $0.11\%$ in the outer halo. These contrasting distributions demonstrate that the regions containing most of the $r$-process material are not necessarily those preserving the clearest signatures of individual enrichment events. The halo contains predominantly accreted stellar populations, consistent with the preservation of strong enrichment signatures in small, chemically inhomogeneous progenitor systems. However, enriched stars also form within the main Galactic progenitor, emphasizing that their present-day locations do not uniquely determine their formation environments.

\item At later times, mixing transforms the $r$-process signature from a highly stochastic fossil record into a large-scale Galactic abundance pattern. As the Galaxy evolves, repeated enrichment, gas recycling, galactic fountains, and mixing progressively disperse neutron star merger ejecta. The resulting disk abundance distribution reflects the different enrichment timescales of prompt $\alpha$-element production, delayed Type Ia supernovae, and neutron star mergers. The present-day spatial distributions of [Eu/Fe] and [Eu/O] therefore contain information not only about nucleosynthetic yields, but also about the transport and mixing of metals through the Galactic disk.

\item The present-day stellar inventory accounts for only a fraction of the cumulative $r$-process production by neutron star mergers. Approximately $32\%$ of the Eu synthesized over the simulated Galactic history is represented in the selected stellar populations at $z=0$. The spatial distribution of enrichment provides a physical context for this difference. Unlike the more concentrated enrichment associated with core-collapse supernovae, neutron star mergers can deposit their ejecta at greater Galactocentric distances, where subsequent incorporation into stars is less efficient and transport into the circumgalactic medium is more likely. The extended gas-phase Eu distribution relative to prompt $\alpha$-element enrichment is consistent with this picture. The stellar $r$-process inventory therefore reflects not only the integrated nucleosynthetic production, but also the location of enrichment and the subsequent retention, transport, and recycling of enriched material.

\item The Galactic fossil record may extend to the radioactive inventories inherited by rocky planetary systems. For 1,199 stellar particles near the solar circle with $-0.5<[{\rm Fe/H}]<0.5$, the [Eu/O] distribution has a median of $-0.17$ dex and a standard deviation of $0.15$ dex. Only $5.5\%$ of these particles have ${\rm [Eu/O]}>0.06$, an illustrative high-radiogenic-inventory benchmark motivated by the planetary thermal-evolution calculations of \citet{Nimmo2020,2025ApJ...991L..39C}. These variations suggest that planet-forming environments with similar metallicities can inherit different relative abundances of heavy $r$-process elements, potentially producing differences in the initial inventories of long-lived radionuclides. Galactic chemical evolution therefore provides a source of diversity in planetary thermal histories beyond differences in planetary mass, composition, and orbital environment.

\end{itemize}

Taken together, these results illustrate a continuous chain connecting neutron star mergers to the present-day structure of the Milky Way. A merger initially produces a localized chemical perturbation whose ejecta can subsequently be dispersed through the interstellar and circumgalactic media, incorporated into new generations of stars, and redistributed further as galaxies merge and the Milky Way assembles. The abundance measured in a star today therefore reflects both the nucleosynthetic history of its constituent material and the dynamical evolution of the gas and stellar populations through which that material has passed.

This perspective also reconciles two complementary views of Galactic $r$-process enrichment. The integrated stellar inventory is dominated by the massive bulge and disk, where successive generations of stars have accumulated the products of many enrichment events. In contrast, the incidence of strongly enhanced stars is greatest in the inner halo, where chemically distinct stellar populations preserve signatures of localized enrichment and hierarchical assembly. At low metallicity, large star-to-star abundance variations reveal the discrete nature of rare enrichment events. At higher metallicity, progressively efficient mixing
produces smoother abundance distributions whose spatial variations reflect the accumulated enrichment history of the Galactic disk. The same underlying neutron star merger population can therefore leave qualitatively different signatures across Galactic environments and evolutionary stages.

The fossil record does not end with stars. Long-lived radioactive nuclei produced by neutron star mergers can ultimately be incorporated into rocky planets, where they contribute to internal heating billions of years after the merger that created them. In this sense, the consequences of a neutron star merger propagate across an extraordinary range of scales: from a single compact-object collision, through the chemical and dynamical assembly of a galaxy, to the geophysical evolution of planetary systems. The distribution of heavy elements in the Milky Way is therefore not only a record of where they were made, but also of how the Galaxy assembled, mixed, and continually recycled the products of its most extreme stellar events.

Looking forward, measurements of heavy $r$-process abundances in host stars, together with the abundances of major planet-building elements, could provide valuable constraints on the initial radioactive inventories of rocky planets. Combined with models of planetary formation and thermal evolution, these measurements could help distinguish planets with similar bulk properties but potentially different internal histories. For future efforts to characterize Earth analogs, including the Habitable Worlds Observatory, such chemical information
could complement atmospheric observations by placing the evolution of planetary interiors within the broader context of Galactic chemical evolution.

\section*{Acknowledgments}
We thank Francis Nimmo, Sandy Faber, Anne Noer Kolborg, Ryan Foley, Phil Macias, Matthew Shetrone, Natalie Batalha, Anna Frebel, and Gabriela Montes for many insightful discussions that helped shape the development and interpretation of this work. Dedicated to the memory of Joel Primack, whose legacy continues to inspire us. The UCSC team is supported in part by the Heising-Simons Foundation, the Vera Rubin Presidential Chair at UCSC, and the National Science Foundation (AST-2447606, AST-2307710, AST-2206243, AST-2150255 and AST-1911206). This research was also made possible through funding from the Lamat Institute \citep{2025NatAs...9.1770Q}. The authors used OpenAI Codex \citeyearpar{OpenAI2025_Codex}\! for assistance with manuscript editing.

\bibliography{sample701}{}
\bibliographystyle{aasjournalv7}

\end{document}